\documentclass{jocg}
\usepackage{amsmath,amsfonts,amsthm}
\usepackage{graphicx}

\pdfoutput=1 %To ensure pdflatex processing. This might avoid problems e.g. when uploaded your document on arXiv

\title{%
  \MakeUppercase{Bowyer-Watson Algorithm for Delaunay
  \newline Triangulation on Hyperbolic Surfaces}
}

\author{%
  Vincent~Despré,%
  \thanks{\affil{Université de Lorraine, CNRS, Inria, LORIA, F-54000 Nancy, France},
          \email{\{vincent.despre, dorian.perrot, marc.pouget\}@inria.fr}}\,
  Dorian~Perrot\footnotemark[1],\,
  and Marc~Pouget\footnotemark[1]
}

\hypersetup{
    colorlinks=true,
    linkcolor=blue,
    citecolor=ForestGreen,
    filecolor=magenta,
    urlcolor=cyan,
    pdftitle={Overleaf Example},
    pdfpagemode=FullScreen,
    }

\usepackage[svgnames]{xcolor}
\usepackage{calrsfs} %pour avoir des belles lettres caligraphiées comme dans les Springer
\usepackage[ruled]{algorithm2e}

\makeatletter % change the catcode of @ to 11
	\edef\orig@output{\the\output}
	\output{\setbox\@cclv\vbox{\unvbox\@cclv\vspace{0pt plus 20pt}}\orig@output}
\makeatother % changes the catcode of @ back to 12

\newcommand{\C}{\mathbb{C}}	%ensemble des nombres complexes
\newcommand{\R}{\mathbb{R}}	%ensemble des nombres réels
\newcommand{\Z}{\mathbb{Z}}	%ensemble des entiers relatifs
\newcommand{\N}{\mathbb{N}}	%ensemble des entiers positifs
\newcommand{\systole}{\sigma} %notation pour la longueur de la systole
\newcommand{\dummy}{\mathcal{F}} %ensemble des dummy points
\newcommand{\e}{\varepsilon} %ensemble des dummy point union des points de \P.
\newcommand{\rep}[1]{{{\widetilde{#1}}^0}} % le représentant unique dans le domaine fondamental de départ
\newcommand{\T}{T} %pour désigner une triangulation
\newcommand{\DT}{DT} %pour dire d'une triangulation qu'elle est de Delaunay
\newcommand{\proj}{\pi} %projection de H2 sur Delta

\DeclareMathOperator{\arcsinh}{arcsinh}	%argument de sinus hyperbolique
\DeclareMathOperator{\arccosh}{arccosh}	%argument de cosinus hyperbolique
\DeclareMathOperator{\id}{id} %fonction identité
\DeclareMathOperator{\St}{star} %(open) star vertex
\renewcommand{\S}{S} %surface hyperbolique
\renewcommand{\P}{\mathcal{P}} %ensemble des points de la surface hyperbolique dont on veut calculer la triangulation
\renewcommand{\H}[1][2]{\mathbb{H}^{#1}} %espace hyperbolique de dimension [arg=2].
\renewcommand{\tilde}{\widetilde} %Le widetilde est plus élégant et on pourra changer si besoin.
\newcommand*{\EnsembleQuotient}[2]% pour écrire des quotient de groupe/action à droite
{\ensuremath{
    #1/\!\raisebox{-.65ex}{\ensuremath{#2}}}}

\newcommand*{\LEnsembleQuotient}[2]% pour écrire des quotient de groupe/action à gauche
{\ensuremath{
	\!\raisebox{-.65ex}{\ensuremath{#2}} \backslash #1 }}

\theoremstyle{plain}
\newtheorem{theorem}{Theorem}
\newtheorem{corollary}[theorem]{Corollary}
\newtheorem{proposition}[theorem]{Proposition}
\newtheorem{lemma}[theorem]{Lemma}

\theoremstyle{remark}

\theoremstyle{definition}
\newtheorem{definition}[theorem]{Definition}

\begin{document}

%%%%%%%%%%%%%%%%%%%%%%%%%%%%%%%%%%%%%%%%%%%%%%%%%%%%%%%%%%%%%%%%%%%%%%%%%%%%%%%%%%%%
%%%%%%%%%%%%%%%%%%%%%%%  (sommaire) et abstract %%%%%%%%%%%%%%%%%%%%%%%%%%%%%%%%%%%%
%%%%%%%%%%%%%%%%%%%%%%%%%%%%%%%%%%%%%%%%%%%%%%%%%%%%%%%%%%%%%%%%%%%%%%%%%%%%%%%%%%%%

\maketitle

\begin{abstract}
  The well known Bowyer-Watson algorithm constructs the Delaunay triangulation
  of a point set in the plane incrementally. The restoration of the Delaunay
  property in the conflict zone of an inserted point is non-ambiguous since this
  zone is a topological disk. This property no longer holds on a surface with
  non-trivial topology.  We propose an extension of the Bowyer-Watson algorithm
  to hyperbolic surfaces. Our algorithm uses a thin/thick decomposition of the
  hyperbolic surface~\cite{2025LanuelPhD}. It first computes an initial point
  set together with its Delaunay triangulation via an epsilon-net sampling of
  the surface.
  We prove that the insertion procedure in the thick part of the surface can be
  done as in the original algorithm in the plane. We design a new procedure for
  the insertion in the thin part to overcome the possibly non-trivial topology
  of the conflict zone.
\end{abstract}

%\setcounter{tocdepth}{2} % Table des matières jusqu'aux sous-sections
%\tableofcontents

%%%%%%%%%%%%%%%%%%%%%%%%%%%%%%%%%%%%%%%%%%%%%%%%%%%%%%%%%%%%%%%%%%%%%%%%%%%%%%%%%%%%
%%%%%%%%%%%%%%%%%%%%%%%%%%% Introduction %%%%%%%%%%%%%%%%%%%%%%%%%%%%%%%%%%%%%%%%%%%
%%%%%%%%%%%%%%%%%%%%%%%%%%%%%%%%%%%%%%%%%%%%%%%%%%%%%%%%%%%%%%%%%%%%%%%%%%%%%%%%%%%%
\section{Introduction}

A \emph{hyperbolic surface} is a surface endowed with a Riemannian metric of constant negative curvature.
These surfaces play a fundamental role in the study of Riemannian geometry: every Riemann surface of
genus at least two is conformally equivalent (i.e., biholomorphic) to a unique
hyperbolic surface~\cite[Section~1.7]{buser_geometry_2010}.
In light of this universal property, it is unsurprising that hyperbolic surfaces
have occupied a central place in geometric research for more than a century.  In
the computer science community, hyperbolic geometry first appeared as a tool for
proving combinatorial or Euclidean results. A landmark contribution of this type
is the work of Sleator, Tarjan, and Thurston on the diameter of the flip graph
of triangulated polygons~\cite{stt-1986}.  A broader perspective on this line of
work was later provided by Eppstein in his survey~\cite{epp-2003}.

There are also algorithmic studies focused on hyperbolic surfaces themselves,
notably for Delaunay triangulations on such surfaces.
Our work aims at designing an efficient Delaunay algorithm for a large number of
points. % on a hyperbolic surface.
As explained in Ebbens et al.~\cite{ebbens:hal-03664678}, the preferred method
in this case is the Bowyer algorithm. In particular, it is used in the CGAL
project for Delaunay triangulations in the Euclidean case and  also on the
sphere~\cite{cgal:rtw-tos2-25b} and quotients of flat
spaces~\cite{cgal:k-pt2-13-25b,cgal:ct-pt3-25b,caroli:hal-02954152}.
Recall that the Bowyer algorithm inserts the points
one by one and maintains a Delaunay triangulation. When inserting a point $p$
into the current Delaunay triangulation,
it first computes the \emph{conflict zone} of $p$, that is, the set of triangles
whose circumdisks contain $p$, and then rebuilds a Delaunay triangulation by
creating a star around $p$. A crucial requirement for the correctness of the
algorithm is that the conflict zone of $p$ forms a topological disk.

In the hyperbolic setting, the Bowyer algorithm was first generalized to the
hyperbolic plane~\cite{bdt-2013}, and later to some specific hyperbolic surfaces
like the Bolza surface~\cite{iordanov_implementing_2017,ebbens:hal-03664678}.
On a surface, the conflict zone may no longer be a topological disk. To overcome
this issue, following an idea of~\cite{bogdanov_delaunay}, the above mentioned works compute a set of \emph{dummy points}
$\dummy$ as a preprocessing step, ensuring that the conflict zone of any
additional point will indeed be disk-like. They proved that it suffices to
choose $\dummy$ dense enough with respect to the systole of~$\S$, that is the length of a smallest non-contractible closed geodesic.
However, determining the systole or the dummy points for an arbitrary hyperbolic surface and computing the input Delaunay triangulation is non-trivial. In particular, it requires a distinct algorithm to compute Delaunay triangulations in the preprocessing step.

{The method of Delaunay refinement}
has recently been used to compute dummy
points {~\cite{ebbens:hal-03664678} or more generally $\e$-nets.}
Let us recall its definition. Let $(X,d)$ be a metric space and $\varepsilon >0$. As
defined in~\cite{clarkson_building_2006}, a set $A$ included in $X$ is an
\textit{$\varepsilon$-covering} if the closed balls of radius $\varepsilon$
centered at each $a \in A$ cover $X$, i.e.
$ X = \bigcup_{a \in A} \overline{B(a, \varepsilon)} $. The set $A$ is an
\textit{$\varepsilon$-packing} if the open balls of radius $\varepsilon / 2$
centered at each $a$ in $A$ are pairwise disjoint, i.e.
$\forall a \neq b \in A$, $B(a, \varepsilon / 2) \cap B(b, \varepsilon / 2) =
\emptyset$. The set $A$ is an \textit{$\varepsilon$-net} if it is both an
$\varepsilon$-covering and an $\varepsilon$-packing.
The computation of $\e$-nets on hyperbolic
surfaces~\cite{despre_computing_2024,esa2025} is achieved via
Delaunay triangulations using the flip algorithm~\cite{despre_flipping_2020}
which is a different strategy than the Bowyer algorithm.
However, a naive application of this method produces a set of dummy points whose
size is unbounded in general.
This unbounded number of points is explained by the structure of collars of
hyperbolic surfaces as recalled in Theorem~\ref{thme:collar thme}.
Specifically, if $\S$ has a small closed geodesic curve, it must contain an
embedded thin cylinder surrounding this curve. The width of this cylinder tends
to infinity as the length of the curve approaches 0, requiring a linear number
of points to cover the cylinder relative to its width. However, the collar
theorem also states that these problematic regions are contained within at most
$3g-3$ disjoint collars.  Lanuel's PhD thesis~\cite{2025LanuelPhD} introduces
the notion of a pseudo $\varepsilon$-net, which is designed to cover only the
$\varepsilon$-thick part of $\S$, which is the complement of the
$\varepsilon$-collars, see Definition~\ref{def:e_collar}. This approach yields a
bounded number of points, less than $16(g-1)/\varepsilon^2+3g-3$, which is independent
of the systole.

{We first almost directly use the pseudo $\e$-net algorithm of Lanuel's
  PhD thesis~\cite{2025LanuelPhD} to compute a set of dummy points restricted to
  the thick part of the surface. This preprocessing algorithm also computes the
  Delaunay triangulation of the dummy points via the flip
  algorithm~\cite{despre_flipping_2020}.  Our first main contribution is to
  prove that starting from this Delaunay triangulation, the insertion of a new
  point in the thick part of the surface works as in the classical Bowyer
  algorithm. Our second contribution is the design of a new algorithm for the
  insertion in the thin part.}
Also, the parameter $\varepsilon$ should be as large as possible to minimize the
number of dummy points. Finally, we prove that the Bowyer algorithm can be
extended to any hyperbolic surface using a variant of a pseudo $\e_0$-net as set
of dummy points for the value $\e_0:=\ln(2)/8$.
{As mentioned in the previous work, the advantage of the Bowyer algorithm
  is its efficiency when the number of points is large so that the fact that our
  output contains in addition the dummy points should only be a minor
  drawback. Still we also discuss the conditions under which a dummy point may
  be removed.}

Section~\ref{sec background} presents the basics of hyperbolic geometry and the
classical Bowyer algorithm. Section~\ref{sec:construction of dummy
  points} details the construction of the dummy points used to initialize the
main algorithm, which is then described and analyzed in
Section~\ref{sec:Algorithm}. Section~\ref{sec:conflict zone 4eps-thin part}
provides the key arguments used
to prove the correctness and the termination of the insertion step, both in the
$4\varepsilon_0$-thin part and the $4\varepsilon_0$-thick part of the surface. The proofs of some technical quantitative lemmas are postponed to Appendix~\ref{sec:proof distance w-d}.
Section~\ref{sec:Illustration} illustrates the insertion process of our algorithm on an example. Appendix~\ref{sec:DL triangulation in H} proves the existence of the Delaunay triangulation for a (possibly infinite) set of points without accumulation point, for which we were  not able to find a reference in the literature.

%%%%%%%%%%%%%%%%%%%%%%%%%%%%%%%%%%%%%%%%%%%%%%%%%%%%%%%%%%%%%%%%%%%%%%%%%%%%%%%%%%%%
%%%%%%%%%%%%%%%%%%%%% Background and notation %%%%%%%%%%%%%%%%%%%%%%%%%%%%%%%%%%%%%%
%%%%%%%%%%%%%%%%%%%%%%%%%%%%%%%%%%%%%%%%%%%%%%%%%%%%%%%%%%%%%%%%%%%%%%%%%%%%%%%%%%%%
\section{Background and Notation} \label{sec background}

%%%%%%%%%%%%%%%%%%%%%%%%%%%%%%%%%%%%%%%%%%%%%%%%%%%%%%%%%%%%%%%%%%%%%%%%%%%%%%%%%%%%
%%%%%%%%%%%%%%%%%%%%%%%%%%%%%%%%%%%%%%%%%%%%%%%%%%%%%%%%%%%%%%%%%%%%%%%%%%%%%%%%%%%%
\subsection{Hyperbolic Surfaces}
We work with the Poincaré disk model of the hyperbolic plane $\H$ with the
hyperbolic distance $d_h$. It is represented as the unit disk of the complex
plane $\C$ where the boundary (i.e. the unit circle) represents points at
infinity. The geodesic lines are either diameters of the unit disk, or circular
arcs that meet the boundary circle orthogonally. The curve whose points have the
same orthogonal distance from a given geodesic line $\Delta$ is called a
\textit{hypercycle}. The line $\Delta$ is called the \textit{axis of the hypercycle} and the distance from the hypercycle to $\Delta$ is called the
\textit{radius of the hypercycle}. In the Poincaré disk model a hypercycle is a
circular arc {(or the chord)} that meets the boundary circle at the same points as its
axis. Finally,  hyperbolic circles are Euclidean circles but their hyperbolic
and Euclidean centers differ.

A closed hyperbolic surface $\S$ can be defined as the quotient of the hyperbolic
plane $\H$ by a discrete group of orientation-preserving isometries $\Gamma$.
The universal cover of $\S$ is the hyperbolic plane $\H$, objects of $\H$ will
be noted with a tilde $\tilde{\cdot}$ while those of $\S$ will be noted
without. We note $\rho : \H \rightarrow \S=\H/\Gamma$ this projection. In
particular, for an element $x$ on $\S$, $\tilde{x}$ denotes a lift of $x$ and is
any element of $\rho^{-1}(x)$ which is exactly $\Gamma \cdot \tilde{x}$. A
\textit{copy} of $\tilde{x}$ denotes another lift of $x$, i.e. another element
of $\rho^{-1}(x)$.
A fundamental domain for $\S$ is a connected subset of $\H$ containing exactly
one lift of every point of $\S$, except on its boundary.
In our algorithms, the surface $\S=\H/\Gamma$ is represented by a polygonal
fundamental domain $\Omega_0$ together with its side-pairings generating
$\Gamma$. Without loss of generality~\cite{Despre_Kolbe_Parlier_Teillaud_2025},
we assume that $\Omega_0$ is the Dirichlet domain %$\Dirichlet({\tilde{b})}$
of a lift $\tilde{b}$. Recall that a Dirichlet domain of a point $\tilde{b}$ is
the cell of $\tilde{b}$ in the Voronoi diagram of all the lifts of $b$ in
$\H$.
Note that by duality the Delaunay triangulation of the point $b$ on the surface
is implicitly given.

For more details about hyperbolic surfaces, we refer the reader to the
books~\cite{beardon_geometry_1983, buser_geometry_2010}.

%%%%%%%%%%%%%%%%%%%%%%%%%%%%%%%%%%%%%%%%%%%%%%%%%%%%%%%%%%%%%%%%%%%%%%%%%%%%%%%%%%%%
%%%%%%%%%%%%%%%%%%%%%%%%%%%%%%%%%%%%%%%%%%%%%%%%%%%%%%%%%%%%%%%%%%%%%%%%%%%%%%%%%%%%
\subsection{Thin and Thick Parts}

For $\varepsilon > 0$, a hyperbolic surface $\S$ can be decomposed into its
$\varepsilon$-thin and $\varepsilon$-thick
parts~\cite{parlier_minimal_2023}. The \textit{injectivity radius} $r_p(\S)$ of
$\S$ at $p$ is the supremum of all $r >0$ such that $B(p,r)$, the open ball of
center $p$ and radius $r$, for the metric on $\S$, is isometric to a disk in
$\H$. In particular, $B(p,r)$ is a topologically embedded disk on $\S$ for all
$r \leq r_p(\S)$. The \textit{$\varepsilon$-thin part} of $\S$, denoted
$\S_{\varepsilon}^t$, is the set of points which have an injectivity radius
smaller or equal to $\varepsilon / 2$, i.e.
$\S_{\varepsilon}^t = \{ p \in \S \; | \; r_p(\S) \leq \varepsilon / 2 \}$, and
the $\varepsilon$-thick part, $\S_{\varepsilon}^T$, is its complement on $S$.
The \textit{systole} $\systole$ of a surface is the length of a shortest
non-contractible curve, which is also denoted by $\systole$.
The length of a curve $\gamma$ on $S$ is denoted $l(\gamma)$.

\begin{theorem}[{\cite[Theorem 4.1.1 \& 4.1.6]{buser_geometry_2010}}]\label{thme:collar thme}
  Let $\gamma_1, \ldots, \gamma_m$ be simple closed geodesics on $\S$ of lengths
  smaller than $2 \arcsinh(1)$. Then the following statements hold.
  \begin{enumerate}
  \item The curves $\gamma_1, \ldots, \gamma_m$ are disjoint.
  \item If $g$ is the genus of $\S$ then $m \leq 3g-3$.
  \item The collars
    $ \mathcal{C}(\gamma_i) := \{ p\in \S \; | \; d(p, \gamma_i) \leq
    w(\gamma_i) \} $ of widths
    $ w(\gamma_i) := \arcsinh \left( \frac{1}{\sinh \left( \frac{1}{2}
          l(\gamma_i) \right)} \right) $ are pairwise disjoint for
    $i = 1,\ldots, m$.
  \item If $p$ is in the collar $\mathcal{C}(\gamma_i)$ at distance $d$ from
    $\gamma_i$ then
    $ \sinh( r_p(\S) ) = \sinh \left( \frac{1}{2} l(\gamma_i) \right) \cdot
    \cosh(d). $
  \end{enumerate}
\end{theorem}

\begin{definition}[$\e$-collar]
\label{def:e_collar}
Let $0 < \e \leq 2\arcsinh(1)$ and $\gamma$ be a simple closed geodesic of length
at most $\e$ on a hyperbolic surface $S$. The \emph{$\e$-collar} of $\gamma$ is
$\mathcal{C} (\gamma, \e)=\left\{ x\in\mathcal{C}(\gamma)  : r_x(S)\leq
  \e/2\right\}$.
\end{definition}
{For $\e \leq 2\arcsinh(1)$, the $\varepsilon$-thin part is thus the
  disjoint union of the $\e$-collars of all the simple closed geodesics of
  lengths smaller than or equal to $\e$.}

%%%%%%%%%%%%%%%%%%%%%%%%%%%%%%%%%%%%%%%%%%%%%%%%%%%%%%%%%%%%%%%%%%%%%%%%%%%%%%%%%%%%
%%%%%%%%%%%%%%%%%%%%%%%%%%%%%%%%%%%%%%%%%%%%%%%%%%%%%%%%%%%%%%%%%%%%%%%%%%%%%%%%%%%%
\subsection{Triangulation and Delaunay Triangulation}

A \textit{triangulation }$\tilde{\T}$ of the hyperbolic plane $\H$ is a
partition of a convex subset of $\H$ (that may be $\H$ itself) into
non-intersecting triangles. The edges of $\tilde{\T}$ are hyperbolic segments. A
triangulation $\tilde{T}$ is said to be \textit{Delaunay} if for each triangle
$\tilde{t}$ of $\tilde{T}$ the open disk circumscribing $\tilde{t}$  contains no
vertex of $\tilde{T}$ in $\H$.
{In the following, disks are always considered open sets unless
  explicitly mentioned otherwise.}
Let $\tilde{E}$ be a set of points in $\H$ with no accumulation point, then
there always exists a Delaunay triangulation whose vertices are the points in
$\tilde{E}$ denoted $\DT(\tilde{E})$ (see Appendix~\ref{sec:DL triangulation in H} for details).
In the generic case, i.e. if there are no four cocyclic points in $\tilde{E}$,
then there is a unique Delaunay triangulation. Note that it is not possible to
assume genericity since pseudo $\varepsilon$-nets contain cocyclic points in the
thin parts~\cite[Section III.5]{2025LanuelPhD}.
Consider a point $\tilde{p} \in \H$ that does not belong to $\tilde{E}$. A
triangle $\tilde{t}$ of $\DT(\tilde{E})$ is in \textit{conflict with}
$\tilde{p}$ if it lies in the closed circumdisk of $\tilde{t}$, we consider closed circumdisks to handle non-generic cases. The
\textit{conflict zone of $\tilde{p}$} is the set of triangles in conflict with
$\tilde{p}$ (Figure~\ref{fig: BW algo}).
Let $E$ be a finite set of points in $\S$. A \textit{Delaunay triangulation of
  $E$ on $\S$}, denoted $\DT(E)$, is the image by the projection map
$\rho : \H \rightarrow \S$ of a Delaunay triangulation on $\H$ of the infinite
point set $\rho^{-1}(E)$.  Similarly, a triangle in conflict with a point
$p \in \S$ and the conflict zone of $p$ are respectively the images by $\rho$ of
a triangle in conflict with $\tilde{p}$ and the conflict zone of $\tilde{p}$,
for any lift $\tilde{p}$ of $p$.

%%%%%%%%%%%%%%%%%%%%%%%%%%%%%%%%%%%%%%%%%%%%%%%%%%%%%%%%%%%%%%%%%%%%%%%%%%%%%%%%%%%%
%%%%%%%%%%%%%%%%%%%%%%%%%%%%%%%%%%%%%%%%%%%%%%%%%%%%%%%%%%%%%%%%%%%%%%%%%%%%%%%%%%%%
\subsection{Bowyer-Watson Algorithm}\label{subsec:bowyer algo}

\begin{figure}[!t]
	\centering
	\includegraphics[scale=1, page=11]{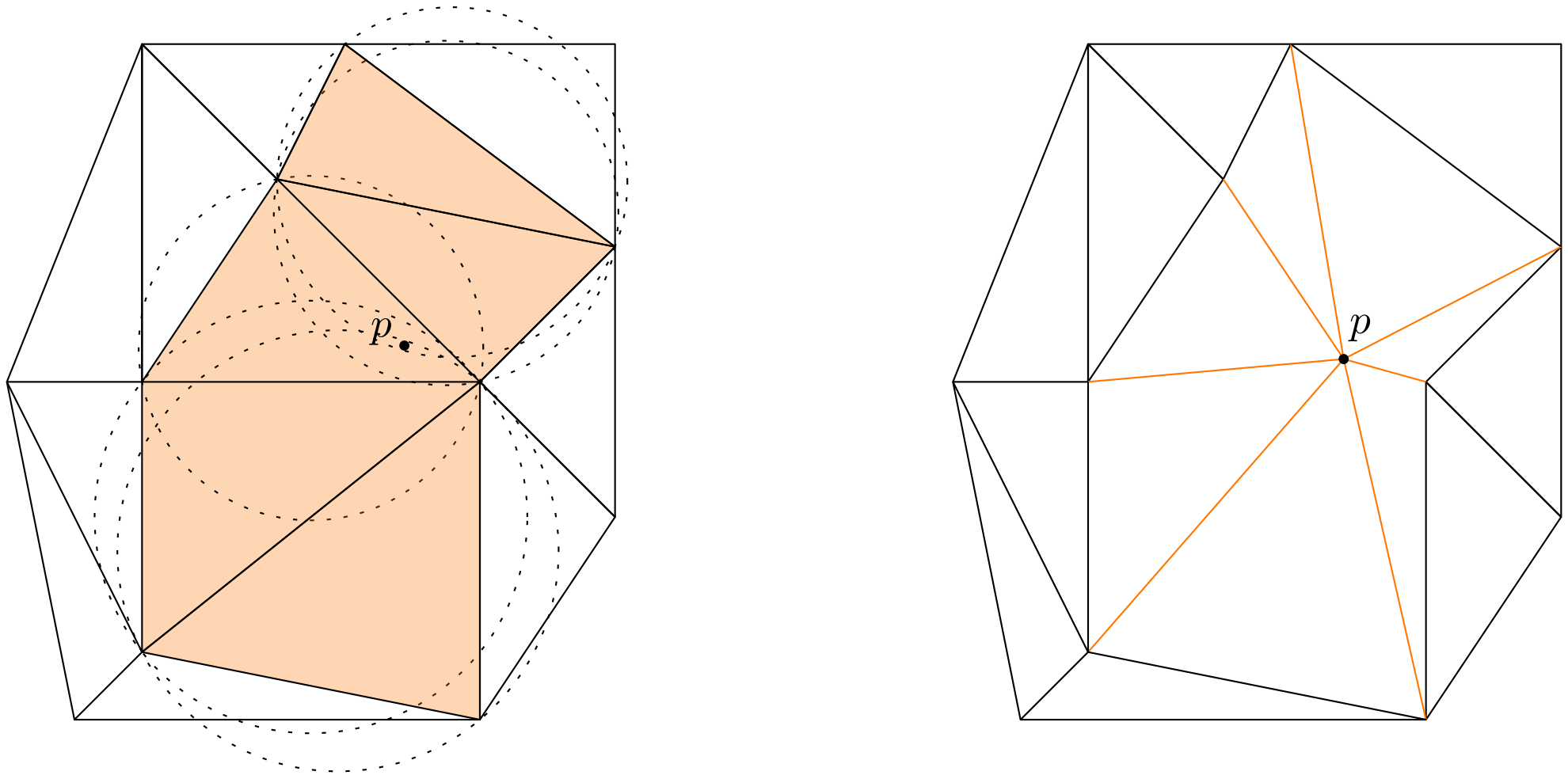}
	\caption{Insertion step of the Bowyer-Watson algorithm: The conflict
          zone of $p$ is the orange region star-shaped at $p$.}
	\label{fig: BW algo}
\end{figure}

The Bowyer-Watson algorithm~\cite{Bowyer_1981,watson81} is an incremental algorithm that
computes a Delaunay triangulation of a set of points in the Euclidean space,
thus in particular in the plane. The incremental step starts with a Delaunay
triangulation $DT$.
To add a new point $p$ in $DT$, the algorithm computes the {conflict zone
  of $p$}, deletes all edges in the interior of this zone and creates new
triangles by connecting $p$ to the vertices on the boundary of the conflict
zone (Figure~\ref{fig: BW algo}).  The key point of this approach is
Theorem~\ref{prop: conflict zone is *shaped} stating that the conflict zone is
star-shaped at the inserted point. For completeness, we give a proof of this fact valid both in the Euclidean and hyperbolic settings using the properties that,
in the Poincaré disk model, circles are Euclidean circles and the intersection
of a disk and a geodesic line is a geodesic segment (possibly
empty). The proof relies on the following useful Lemma~\ref{lem:disque vide 1pt}.

\begin{lemma}\label{lem:disque vide 1pt}
  Let $D$ be the circumdisk of a triangle
  $v_1v_2v_3$ and $p$ a point in $D$. Then, there exists a disk
  $D'$ contained in $D$ and containing $p$ and $v_1$ {on its boundary}.
\end{lemma}

\begin{figure}[!ht]
	\centering
	\includegraphics[scale=1, page=13]{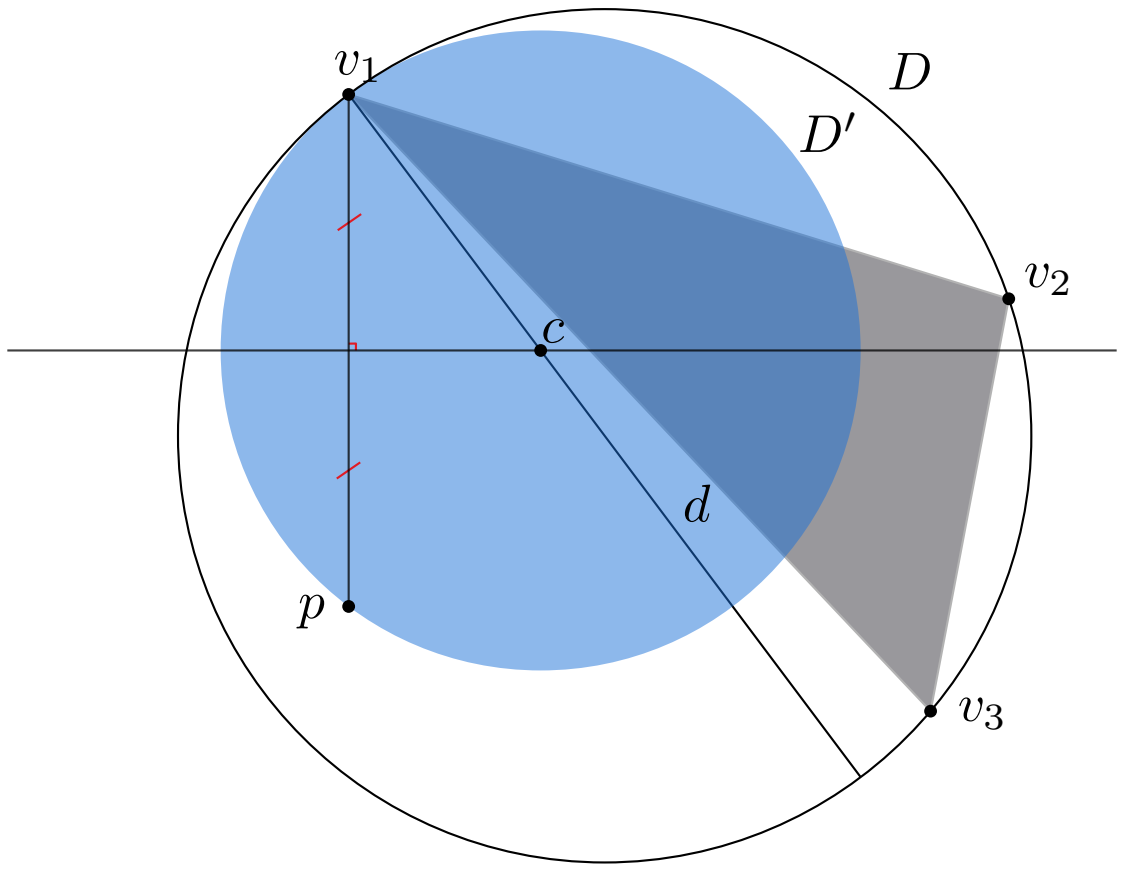}
	\caption{Illustration for the proof of Lemma~\ref{lem:disque vide 1pt}}
	\label{fig: disque vide}
\end{figure}

\begin{proof}
  Let $d$ be the diameter of $D$ passing through $v_1$. As $p$ is
  contained in $D$, the angle between $[v_1,p]$ and $d$ is smaller
  than $\pi /2$. Hence, the perpendicular bisector of $[v_1,p]$ intersects $d$
  at a point $c$ as shown in the Figure~\ref{fig: disque vide}. Let
  $C$ be the circle with center $c$ and passing through $v_1$. This
  circle also passes through $p$ and is internally tangent to the boundary of
  the disk $D$ at $v_1$. Thus, the disk $D'$ bounded by
  $C$ is appropriate.
\end{proof}

\begin{theorem}\label{prop: conflict zone is *shaped}
	The conflict zone of $p$ is star-shaped at $p$.
\end{theorem}

\begin{proof}
  Let $t$ be a triangle in conflict with $p$ and $x$ be a point in $t$. Suppose,
  for the sake of contradiction, that there exists a point $y$ in the segment
  $[p,x]$ that does not belong to the conflict zone of $p$. Then, there exists a
  triangle $\Delta$ containing $y$ that is not in conflict with $p$.  As $x$ is
  outside of $\Delta$, there is a side $e$ of $\Delta$ which intersects the
  segment $[y,x]$. In addition, the endpoints of $e$ are outside
  of the circumdisk of $t$ (see Figure~\ref{fig:proof conflict zone is
    *shaped}). Then $e$ separates the circumdisk of $t$ in two regions, one
  containing $p$ and $y$, and the other containing $x$ and $t$. Then, by
  convexity of the disk, the segments from $p$ to the vertices of $t$ intersect
  $e$. By Lemma~\ref{lem:disque vide 1pt}, these segments are contained in empty
  disks and are thus Delaunay edges of the triangulation with the point $p$
  added. This is in contradiction with the fact that they intersect $e$ that is
  also a Delaunay edge.
\end{proof}

\begin{figure}[!ht]
	\centering
	\includegraphics[scale=1, page=25]{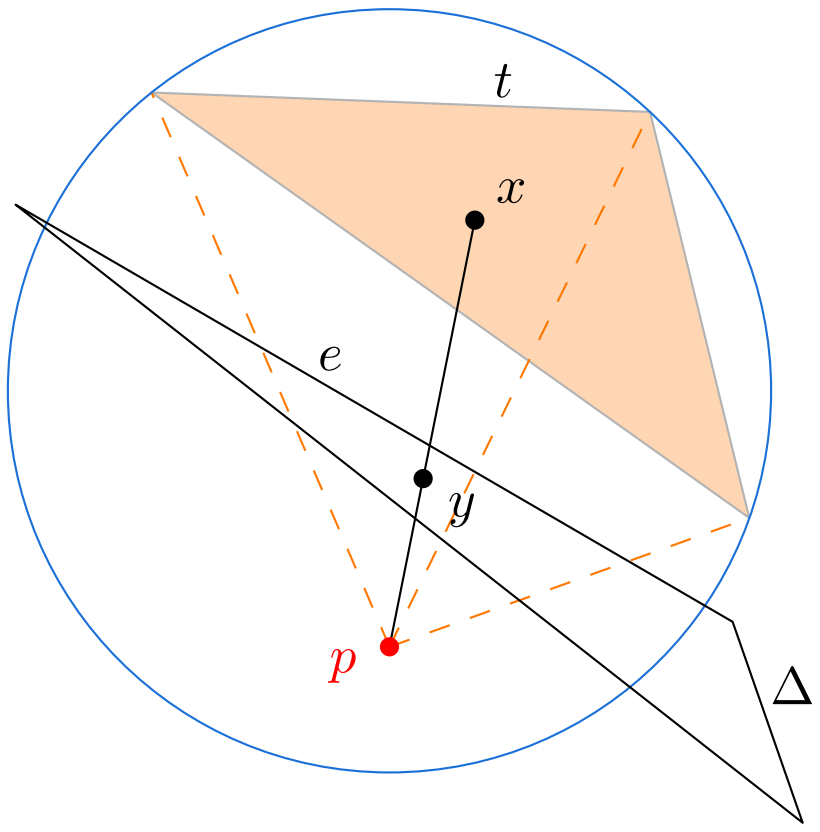}
	\caption{Illustration for the proof of Theorem~\ref{prop: conflict zone is *shaped}.}
	\label{fig:proof conflict zone is *shaped}
\end{figure}

%%%%%%%%%%%%%%%%%%%%%%%%%%%%%%%%%%%%%%%%%%%%%%%%%%%%%%%%%%%%%%%%%%%%%%%%%%%%%%%%%%%%
%%%%%%%%%%%%%%%%%%%%%%%%%%%%% Section 1 %%%%%%%%%%%%%%%%%%%%%%%%%%%%%%%%%%%%%%%%%%%%
%%%%%%%%%%%%%%%%%%%%%%%%%%%%%%%%%%%%%%%%%%%%%%%%%%%%%%%%%%%%%%%%%%%%%%%%%%%%%%%%%%%%
\section{Dummy Points and Thin/Thick Decomposition}
\label{sec:construction of dummy points}

\subsection{Hyperbolic Surface Triangulation Data Structure} \label{subsec:data structure}

\begin{figure}[!ht]
  \centering \includegraphics[scale=1, page=8]{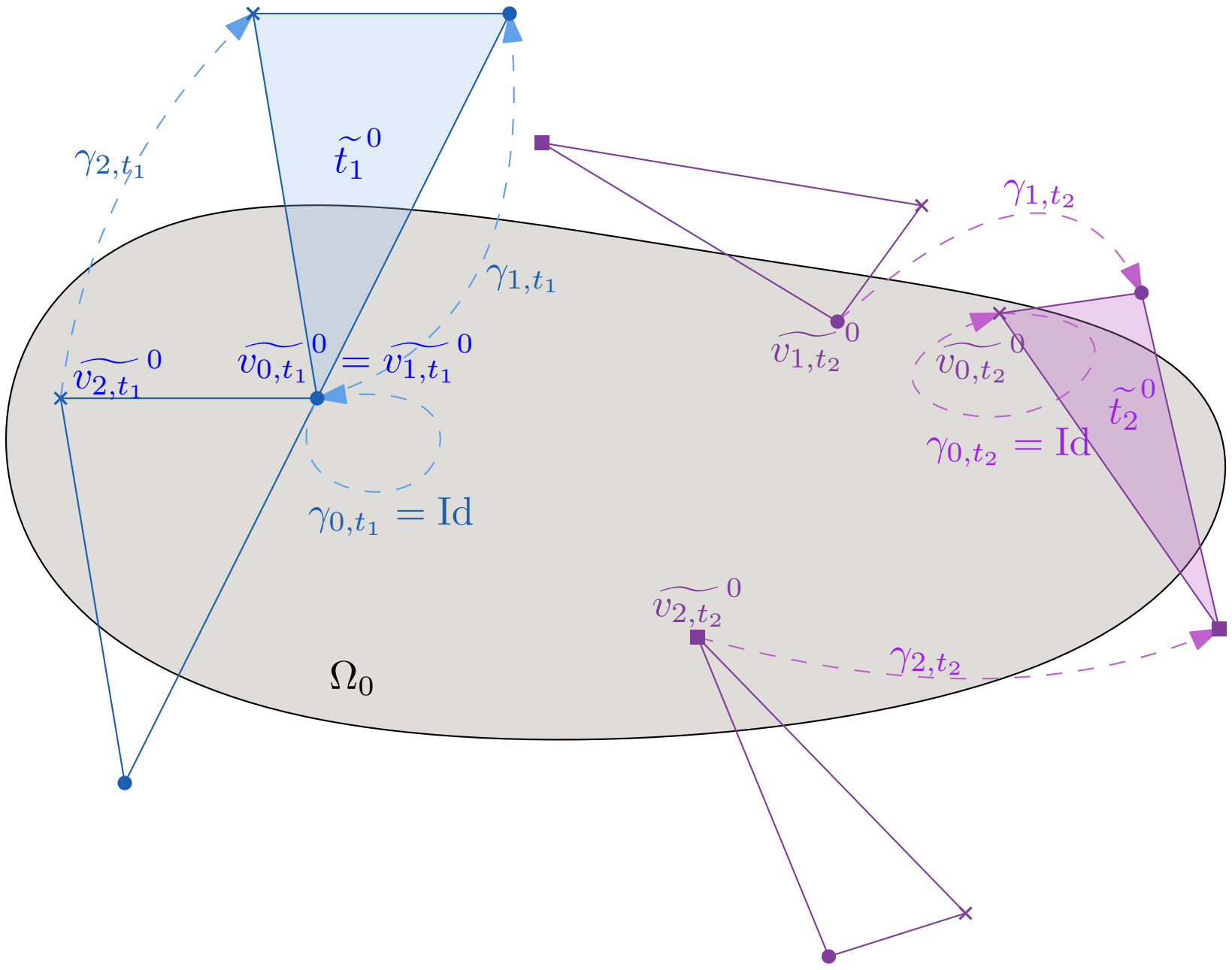}
  \caption{Triangulation data structure.  Hyperbolic triangles are schematically
    represented with straight lines. The triangle $t_1$ has two lifts, shown in
    blue, inside the fundamental domain $\Omega_0$, each with two vertices
    corresponding to the same point on the surface. The triangle $t_2$ has three
    lifts, shown in purple, each with a single vertex inside $\Omega_0$.}
  \label{fig:data structure}
\end{figure}

Recall that the surface $\S$ is given by a fundamental domain $\Omega_0$ in the
form of a Dirichlet domain of a point $b$ so that the group  $\Gamma$ of the
surface is generated by the side-pairings of this domain.  Our algorithms use
the triangulation data structure of~\cite{despre_flipping_2020}
where each point $p$ of the surface has a unique lift $\rep{p}$ in $\Omega_0$.
A vertex $v$ has a constant-time access to $\rep{v}$ and one of its incident
triangles.
A triangle $t$ has a constant-time access to its three vertices $v_0, v_1, v_2$,
its three adjacent triangles, and three isometries
$\gamma_{0,t}, \gamma_{1,t}, \gamma_{2,t}$ in $\Gamma$ defined as follows. In
general $t$ does not have a lift included in $\Omega_0$ but it always has a lift
$\rep{t}$ with its vertex $\tilde{v_{0,t}}$ in $\Omega_0$ (see
Figure~\ref{fig:data structure}). Then $\gamma_{0,t}, \gamma_{1,t}$ and
$\gamma_{2,t}$ are the isometries such that
$\gamma_{i,t}^{-1} \cdot \tilde{v_{i,t}} = \rep{v_{i,t}}$ for $i=0,1,2$. Note
that by definition $\gamma_{0,t} = \id$, and that
$\gamma_{0,t}^{-1} \cdot \rep{t}, \gamma_{1,t}^{-1} \cdot \rep{t}$ and
$\gamma_{2,t}^{-1} \cdot \rep{t}$ are all the lifts of $t$ having at least one
vertex in $\Omega_0$. In our data structure, two adjacent triangles
$t$ and $t'$ on the surface could be represented by two triangles $\rep{t}$ and
$\rep{t'}$ which are not adjacent in $\H$. However, there is an isometry
$\gamma$ in $\Gamma$ such that $\rep{t}$ and $\gamma \cdot \rep{t'}$ are
adjacent.

To encode an $\varepsilon$-thin/thick decomposition, we add labels to vertices.
A vertex that is in an $\varepsilon$-thin collar $\mathcal{C} (\gamma, \e)$
is labeled [thin, $\Delta, T$] where $T$ is the hyperbolic translation in
$\Gamma$ associated to the closed geodesic $\gamma$ and $\Delta$ is its axis
intersecting $\Omega_0$. A vertex that is in the  $\varepsilon$-thick part is
labeled  [Thick].

\subsection{Naive Dummy Points Algorithm}\label{sec:naive dummmy points algorithm}
 To ensure that all conflict zones are topological balls,
\cite[Prop. 3]{ebbens:hal-03664678} introduces the {\em validity condition} for
a set of points $Q$ on a surface $\S$: $\delta(Q)< \sigma/2$, where
$\delta(Q)$ is the greatest diameter of a disk in $\H$ that does not contain any
point of $\rho^{-1}(Q)$ and $\sigma$ is the systole of $\S$. The validity
condition prevents the graph of edges of the Delaunay triangulation of
$\rho^{-1}(Q)$ to have 1- or 2-cycles. This implies that the conflict zone of a
point $p$ with respect to a Delaunay triangulation on $\S$ containing such a
point set $Q$ is a topological disk so that the {classical} Bowyer algorithm applies.

On the other hand, there is an algorithm to compute $\e$-nets on a hyperbolic
surfaces $\S$ that incrementally  adds circumcenters of all Delaunay
triangles of radius larger than $\e$~\cite{despre_computing_2024}. Given an
$\e$-net $Q$ for $\e<\sigma/4$, the largest empty disks in the Delaunay
triangulation of $\rho^{-1}(Q)$ are Delaunay circumdisks and thus
$\delta(Q)\leq 2\e< \sigma/2$. This set $Q$ thus satisfies the validity condition,
{but an approximation of the systole is needed to compute it. A lower
  bound on the systole can be computed thanks to}
\cite[Lemma III.15]{2025LanuelPhD} stating that given an $\e$-net
with $\e<\arcsinh 1$, if $\sigma\leq \e$ then there is a loop edge in the
Delaunay triangulation. This suggests the following algorithm to compute a dummy
points set. First, as in the $\e$-net algorithm, add circumcenters of the largest
Delaunay circumdisks to compute a point set $Q_0$ such that there is no loop
edge in its Delaunay triangulation on $\S$. \cite[Lemma III.15]{2025LanuelPhD}
yields $\sigma> \e':=\delta(Q_0)/2$ and refining again $Q_0$ to an $\e'/4$-net
gives a dummy points set.

The main drawback of this method is that the number of dummy points is in
$\Theta(1/\sigma^{2})$~\cite[Section III.2]{2025LanuelPhD}, it is thus arbitrarily large for surfaces with arbitrarily
small systoles.

\subsection{Dummy Points via a Thin/Thick Decomposition}\label{sec:dummy}
%%%%%%%%%%%%%%%%%%%%%%%%%%%%%%%%%%%%%%%%%%%%%%%%%%%%%%%
To obtain a dummy points set whose size does not depend on the systole, the idea
is to decompose the surface and compute dummy points only for the thick part.
{\cite[Algorithm III.10]{2025LanuelPhD}, computing a pseudo $\e$-net, almost
gives what we need: it identifies the $\e$-collars of the thin part and outputs
an $\e$-net of the $\e$-thick part of a surface.
Algorithm~\ref{alg:Thin/thick-dummy} first uses this pseudo $\e$-net
algorithm with a value $4\varepsilon_0$ to get a $4\varepsilon_0$-net $\dummy_0$
of the $4\varepsilon_0$-thick part. This point set is then refined to an
$\varepsilon_0$-net $\dummy$. To minimize the number of dummy points,
$\e_0=\ln(2)/8$ is chosen as the largest possible value according to the
requirements of \cite[Algorithm III.10]{2025LanuelPhD}.
The rationale for this choice of dummy points is to ensure that they are dense
enough to constrain the conflict zone of a point in the $4\varepsilon_0$-thin
part to be contained in a
collar
and allow us to use the classical Bowyer algorithm in the $4\varepsilon_0$-thick
part (Section~\ref{sec:conflict zone 4eps-thin part}).  According to \cite[Thm.
III.14]{2025LanuelPhD}, the number of dummy points output by
Algorithm~\ref{alg:Thin/thick-dummy} is less than $16(g-1)/\varepsilon_0^2+3g-3$
and depends linearly on the genus of the surface.} The requirement that
the {only vertex $b$ of the input triangulation} should not be in the
$4\varepsilon_0$-thin part comes \cite[Algorithm III.10]{2025LanuelPhD}, it is
easily obtained as explained in \cite[Section III.5.2]{2025LanuelPhD}. {The
termination and correctness of Algorithm~\ref{alg:Thin/thick-dummy} is obtained
directly from the one of \cite[Algorithm III.10]{2025LanuelPhD}}. An output
of the algorithm is illustrated on Figure~\ref{fig:surface thick triangulee}.

\begin{algorithm}[!ht]
  \caption{Dummy points via a thin/thick
    decomposition} \label{alg:Thin/thick-dummy}
  \KwIn{A Delaunay triangulation $DT(b)$ on a single vertex $b$ of a hyperbolic surface
    $\S$, $b\notin 4\varepsilon_0$-thin part with
    $\varepsilon_0 = \ln(2)/8$.}
  \KwOut{The Delaunay triangulation $DT(\dummy)$ such that
    $b\in\dummy\subset S$ and
    \begin{itemize}
    \item $\dummy$ is an $\varepsilon_0$-covering of $S^T_{4\varepsilon_0}$.
     \item $\dummy\cap S^T_{4\varepsilon_0}$ is an $\varepsilon_0$-packing of
      $S^T_{4\varepsilon_0}$.
   \item Points of $\dummy$ are labeled with respect to the
      $4\varepsilon_0$-thin/thick decomposition.
    \end{itemize}
  }

  \textbf{(a)} Compute $\dummy_0$, a pseudo ${4\varepsilon_0}$-net of $S$ \cite[Algorithm
  III.10]{2025LanuelPhD}.

  \quad Label all vertices of $\dummy_0$ as [Thick] but the points on the boundaries
  of ${4\varepsilon_0}$-collars that are labeled [thin,$\Delta$,T] with the data
  of their collars \cite[Lemma III.12]{2025LanuelPhD}.

  \textbf{(b)} Refine $\dummy_0$ to $\dummy\subset S$ by
  inserting the circumcenter $c$ of each Delaunay triangle whose circumradius is
  larger or equal to $\varepsilon_0$ and has at least one vertex in
  $S^T_{4\varepsilon_0}$.

  \quad If all vertices of the triangle are labeled [Thick] then label $c$ by
  [Thick];

  \quad Else at least one vertex is labeled [thin,$\Delta$,T],

  \quad\quad if $d_h(\rep{c},T(\rep{c}))\leq 4\varepsilon_0$ then label $c$ by
  [thin,$\Delta, T$], and else by [Thick].
\end{algorithm}

\begin{figure}[!ht]
  \centering
  \includegraphics[scale=1, page=4]{ipe_dessins.pdf}
  \caption{A hyperbolic surface of genus $3$ with two collars and systoles
    $\systole_{\mathcal{C}_1}, \systole_{\mathcal{C}_2}$. The collars, in blue,
    contain the $4\e_0$-collars, highlighted in green, with boundary points $b^1_1,b^1_2,b^2_1, b^2_2$.}
  \label{fig:surface thick triangulee}
\end{figure}

%%%%%%%%%%%%%%%%%%%%%%%%%%%%%%%%%%%%%%%%%%%%%%%%%%%%%%%%%%%%%%%%%%%%%%%%%%%%%%%%%%%%
%%%%%%%%%%%%%%%%%%%%%%%%%%%%% Section 2 %%%%%%%%%%%%%%%%%%%%%%%%%%%%%%%%%%%%%%%%%%%%
%%%%%%%%%%%%%%%%%%%%%%%%%%%%%%%%%%%%%%%%%%%%%%%%%%%%%%%%%%%%%%%%%%%%%%%%%%%%%%%%%%%%
\section{Conflict Zone} \label{sec:conflict zone 4eps-thin part}
We now investigate the conflict zone of a point \(p\) in a given Delaunay triangulation \(DT\) of a point set \(\mathcal{P}\), where \(\mathcal{P}\) includes a set of dummy points computed by Algorithm~\ref{alg:Thin/thick-dummy}.
In order to adapt the Bowyer algorithm in a meaningful way, we first show that the resulting conflict zones possess sufficient structure to permit a direct reconstruction of the Delaunay triangulation of \(\mathcal{P} \cup \{p\}\).

%%%%%%%%%%%%%%%%%%%%%%%%%%%%%%%%%%%%%%%%%%%%%%%%%%%%%%%%%%%%%%%%%%%%%%%%%%%%%%%%%%%%
\subsection{Conflict Zone in \texorpdfstring{$4\varepsilon$}{4ε}-Thick Part}
If $p$ is in the $4\varepsilon_0$-thick part of $\S$,  Theorem~\ref{thme:au plus un releve de p par disque} proves that the set of conflicting triangles of a lift $\tilde{p}$ of $p$ contains only this lift and that there is no Delaunay loop edge in the $4\varepsilon_0$-thick part. In particular, Theorem~\ref{thme:au plus un releve de p par disque} implies that
every empty disk $\tilde{D}$ is such that
$\rho(\tilde{D}) \cap \S_{4\varepsilon_0}^T$ is a topological ball on $\S$.
We show, in Section~\ref{sec:correctness}, that this implies that the classical
Bowyer method works for the insertion of $p$ in $DT$.
The proof of Theorem~\ref{thme:au plus un releve de p par disque} uses the following  lemmas.

\begin{lemma}[{\cite[th 4.1.5]{buser_geometry_2010}} ]\label{lem:Buser injectivity radius}
	Let $p$ be a point of $\S$ and $r_p(\S)$ its injectivity radius. \\
	We have $2 r_p(\S) = l(\mu_p)$ where $\mu_p$ is the shortest geodesic loop at $p$.
\end{lemma}

We study different cases depending on the location of the conflicting disk
center.

\begin{lemma}\label{lem:c in thick zone}
	Let $\tilde{D}$ be an empty disk with center $\tilde{c}$ in conflict with
	$\tilde{p}$. If $\tilde{c}$ belongs to $\rho^{-1}(\S_{4\varepsilon_0}^T)$ then all
	copies of $\overline{\tilde{D}}$ are pairwise disjoint.
\end{lemma}

\begin{proof}
	As the set $\dummy$ is an $\varepsilon_0$-covering of $\S_{4\varepsilon_0}^T$,
	$\tilde{D}$ has a radius smaller than $\varepsilon_0$. Therefore,
	$\tilde{D}$ is included in the open disk $B(p,2\varepsilon_0)$. However, by
	Lemma~\ref{lem:Buser injectivity radius} we have $r_p(\S) > 2\varepsilon_0$
	because $p$ belongs to $\S_{4\varepsilon_0}^T$ and then $\overline{\tilde{D}}$
	is included in $B(p, r_p(\S))$. The result follows because all lifts of
	$B(p, r_p(\S))$ are pairwise disjoint.
\end{proof}

In the case where the center of an empty disk, which is in conflict with a point
$p$, is in $ \S_{4\varepsilon_0}^t$, the situation becomes more technical. In
fact, two lifts of a conflicting disk may intersect each other, but we will show
that the intersection is included in $\S_{4\varepsilon_0}^t$.

\begin{figure}[!ht]
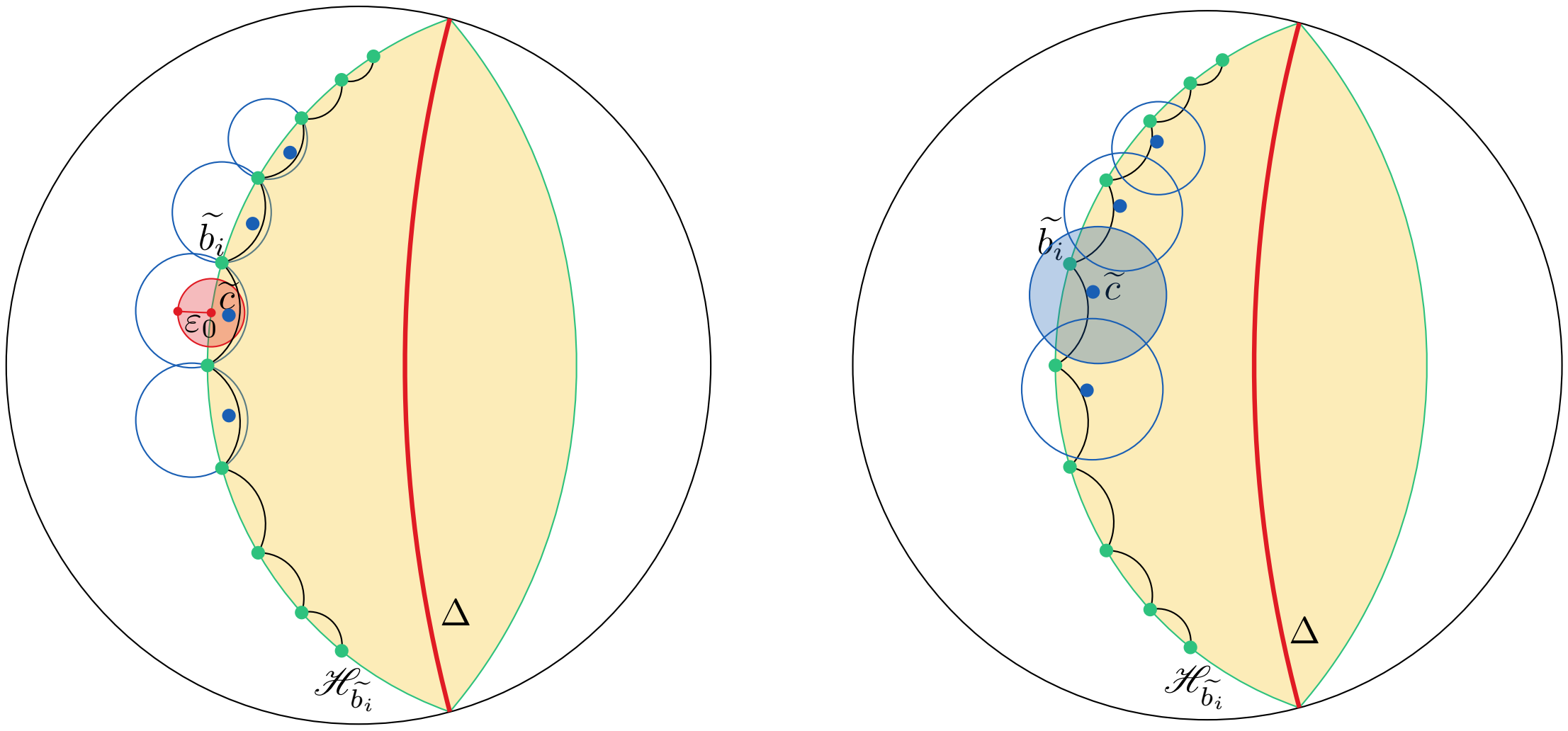

	\begin{minipage}[c]{.48\linewidth}
		\centering
		\includegraphics[scale=1, page=9]{ipe_dessins.pdf}
	\end{minipage}
	\hfill%
	\begin{minipage}[c]{.48\linewidth}
		\centering
		\includegraphics[scale=1, page=10]{ipe_dessins.pdf}
	\end{minipage}
	\caption{The $4\varepsilon_0$-banana of axis $\Delta$ is displayed in
          yellow. Lifts of a point $b_i$ lying on its boundary are shown in
          green, $\tilde{b_i}$ is one of them. In blue: lifts of a disk centered
          at a point $c$ lifting to $\tilde{c}$ inside the
          $4\varepsilon_0$-banana.
        }
	\label{fig:insertion thick part}
\end{figure}

There are two different cases illustrated in the Figure~\ref{fig:insertion thick
  part}. Either the center of the disk is {\em close to} the boundary of the
$4\varepsilon_0$-banana, or the center is {\em far from} it, see
Lemma~\ref{prop:c close to H_b} for the precise definitions. In the first
case (left-hand side of Figure~\ref{fig:insertion thick part}), no two lifts of
the disk can intersect outside the $4\varepsilon_0$-banana, otherwise there
would exist a ball of radius $\varepsilon_0$ included in the disk, implying that
the disk contains a point of the triangulation. In the second case (right-hand
side of Figure~\ref{fig:insertion thick part}), if two lifts of the disk
intersect outside the $4\varepsilon_0$-banana, then the disk would contain a
hypercycle arc of the boundary greater than $4\varepsilon_0$. On the other hand,
the dummy points set constructed by Algorithm~\ref{alg:Thin/thick-dummy} contains
one point on each of the boundaries of every
$4\varepsilon_0$-collars~\cite[Algorithm III.10]{2025LanuelPhD}.  This implies
that the disk contains at least one dummy point.  We use the
technical Lemma~\ref{lem:dist w-d} whose proof is in Appendix~\ref{sec:proof distance w-d}.

\begin{lemma}\label{lem:dist w-d}
  Define $d:= d_h([\tilde{b_i}, T(\tilde{b_i})], \Delta)$ and let $w$ be the
  radius of the hypercycle $\mathcal{H}_{\tilde{b_i}}$ of axis $\Delta$ passing
  through $\tilde{b_i}$ and $T(\tilde{b_i})$. We have $w-d < \varepsilon_0$.
\end{lemma}

\begin{lemma}\label{prop:c close to H_b}
	Let $\tilde{D}$ be an empty disk with center $\tilde{c}$ in a $4\varepsilon_0$-banana.
        For every distinct integers $k,l$, one has $T^k(\overline{\tilde{D}}) \cap T^l(\overline{\tilde{D}})
		\cap \rho^{-1} \left( S_{4\varepsilon_0}^T \right) = \emptyset$.
\end{lemma}

\begin{proof}
  For a point $\tilde{x}$ in the $4\varepsilon_0$-banana bounded by two hypercycles
$\mathcal{H}_1$ and $\mathcal{H}_2$, we introduce the notion \textit{close to}
and \textit{far from} $\mathcal{H}_i$ for $i=1,2$. On the hypercycle
$\mathcal{H}_i$, there are lifts $(T^k(\tilde{b_i}))_{k \in \Z}$ spaced
$4\varepsilon_0$ apart since the dummy points set contains a point on each
boundary of $4\varepsilon_0$-collars. In particular, the
geodesic segments $[T^k(\tilde{b_i}), T^{k+1}(\tilde{b_i})]$ coincides with
$\mathcal{H}_i$ at the points $T^k(\tilde{b_i})$ and $T^{k+1}(\tilde{b_i})$. Hence,
each segment defines a region bounded by the $\mathcal{H}_i$-arc from
$T^k(\tilde{b_i})$ to $T^{k+1}(\tilde{b_i})$ and the geodesic segment
$[T^k(\tilde{b_i}), T^{k+1}(\tilde{b_i})]$. If $\tilde{x}$ belongs to one of
these regions we will say that $\tilde{x}$ is close to $\mathcal{H}_i$ and else
that it is far from $\mathcal{H}_i$. For example, in Figure~\ref{fig:insertion
  thick part}, the point $\tilde{c}$ is close to $\mathcal{H}_{\tilde{b_i}}$ on
the left, and $\tilde{c}$ is far from $\mathcal{H}_{\tilde{b_i}}$ on the right.

	We argue by contradiction. Suppose there are two distinct integers $k$ and
	$l$ such that
	$ A_{k,l} := T^k(\overline{\tilde{D}}) \cap T^l(\overline{\tilde{D}}) \cap
	\rho^{-1} \left( S_{4\varepsilon_0}^T \right)$ is nonempty. As $T$ is an
	isometry, we can suppose that $k=0$. Let $\tilde{z} \in A_{0,l}$, then, both $\tilde{z}$ and $T^{-l}(\tilde{z})$ are in $\overline{\tilde{D}}$, and, as the
	translation distance is larger than $4\varepsilon_0$ for all points outside of
	the $4\varepsilon_0$-banana, we deduce that
	$d_h(\tilde{z}, T^{-l}(\tilde{z})) > 4 \varepsilon_0$. It follows that
	$\overline{\tilde{D}}$ has a chord longer than $4\varepsilon_0$, then the
	radius of $\overline{\tilde{D}}$ is larger than $2 \varepsilon_0$. We
	distinguish two cases.

	$\bullet$ If $\tilde{c}$ is close to $\mathcal{H}_{\tilde{b_i}}$, then
        by Lemma~\ref{lem:dist w-d}, we have
        $d_h(\tilde{c}, \mathcal{H}_{\tilde{b_i}}) < \varepsilon_0$. It follows
        that $\tilde{D}$ contains a disk of radius $\varepsilon_0$ and whose
        center lies on $\mathcal{H}_{\tilde{b_i}}$. As the set $\dummy$ is an
        $\varepsilon_0$-covering of $\S_{4\varepsilon_0}^T$, it follows that the
        disk $\tilde{D}$ is nonempty, which is impossible.

	$\bullet$ If $\tilde{c}$ is far from $\mathcal{H}_{\tilde{b_i}}$, let
        $\tilde{h_1}$ and  $\tilde{h_2}$ be the intersection points between
        $\partial \tilde{D}$ and $\mathcal{H}_{\tilde{b_i}}$. As $\tilde{c}$ is
        far from $\mathcal{H}_{\tilde{b_i}}$, the chord from $\tilde{h_1}$ to  $\tilde{h_2}$ separates $\tilde{z}$ and $ T^{-l}(\tilde{z})$ from $\tilde{c}$ and, thus, \( d_h(\tilde{h_1}, \tilde{h_2}) > d_h(\tilde{z}, T(\tilde{z})) > 4
          \varepsilon_0. \) Then, the $\mathcal{H}_{\tilde{b_i}}$-arc from
        $\tilde{h_1}$ to $\tilde{h_2}$ contains a point of
        $(T^k(\tilde{b_i}))_{k \in \Z}$ since it is a $4\e$-net of $\mathcal{H}_{\tilde{b_i}}$. Moreover, the
        $\mathcal{H}_{\tilde{b_i}}$-arc from $\tilde{h_1}$ to $\tilde{h_2}$ is
        included in $\tilde{D}$. It follows that the disk $\tilde{D}$ is
        nonempty, which is impossible.
\end{proof}

To prove Theorem~\ref{thme:au plus un releve de p par disque}, we use the
following known fact about bananas that we prove for completeness.

\begin{lemma}\label{lem:banane disjointe}
	The bananas of a set of simple closed geodesics shorter than $2\arcsinh(1)$
	are pairwise disjoint.
\end{lemma}

\begin{proof}
  Let $\mathcal{B}_1$ and $\mathcal{B}_2$ be two different bananas of axis
  $\Delta_1$ and $\Delta_2$ respectively. If $\mathcal{B}_1$ and $\mathcal{B}_2$
  are lifts of different collars, then, by Theorem~\ref{thme:collar thme}, we
  deduce that they are disjoint. Otherwise $\mathcal{B}_1$ and $\mathcal{B}_2$
  are lifts of a same collar. Denote $w$ its width, $\systole$ its systole, and
  suppose that $\mathcal{B}_1$ and $\mathcal{B}_2$ intersect each other. Then
  there exists a segment of length strictly smaller than $2w$ from $\Delta_1$ to
  $\Delta_2$ included in $\mathcal{B}_1 \cup \mathcal{B}_2$. Therefore, there is,
  on the surface, a path from $\systole$ to $\systole$ that is not homotopic to
  $\systole$ or $\systole^{-1}$ and of length strictly smaller than $2w$. This
  is impossible by Theorem~\ref{thme:collar thme}.
\end{proof}

\begin{theorem}\label{thme:au plus un releve de p par disque}
  Let $\tilde{D}$ be an empty disk in $\tilde{DT}$.
  % If $\varepsilon < \varepsilon_1$, then
  The sets $\overline{\tilde{D}_i} \cap
  \rho^{-1} \left( S_{4\varepsilon_0}^T \right)$, where $\tilde{D}_i$ is a copy
  of $\tilde{D}$, are pairwise disjoint.
\end{theorem}

\begin{proof}
  Let $\tilde{c}$ be the center of $\tilde{D}$. If $\tilde{c}$ belongs to
  $\rho^{-1} \left( S_{4\varepsilon_0}^T \right)$, the result follows by
  Lemma~\ref{lem:c in thick zone}. Otherwise, $\tilde{c}$ belongs to
  $\rho^{-1} \left( S_{4\varepsilon_0}^t \right)$. Let us prove that
  $\overline{\tilde{D}}$ is included in the banana containing its center. In
  fact, if $\tilde{D}$ intersects the boundary of this
  banana,
  then it would have a radius larger than $2\varepsilon_0$ by
  Proposition~\ref{prop:distance from collar to 2eps-collar}. Therefore, there would
  exist a disk of radius $\varepsilon_0$ included in
  $\tilde{D} \cap S_{4\varepsilon_0}^T$ and then $\tilde{D}$ would be
  nonempty. That proves that $\overline{\tilde{D}}$ is included in a banana and
  by Lemma~\ref{lem:banane disjointe}, we deduce that two copies of
  $\overline{\tilde{D}}$ in different bananas are disjoint. Finally, in the same
  banana, by Lemma~\ref{prop:c close to H_b}, we know that the lifts of
  $\tilde{D} $, restricted to the thick part, are pairwise disjoint  which
  completes the proof.
\end{proof}

%%%%%%%%%%%%%%%%%%%%%%%%%%%%%%%%%%%%%%%%%%%%%%%%%%%%%%%%%%%%%%%%%%%%%%%%%%%%%%%%%%%%
\subsection{Conflict Zone in \texorpdfstring{$4\varepsilon$}{4ε}-Thin Part}

Suppose now that \(p\) lies in the \(4\varepsilon_{0}\)-thin part of \(\S\).
In this situation, a conflict zone, even when contained within a single collar, may form a cylinder or an even more intricate shape inside that collar.
Consequently, it may admit infinitely many possible triangulations, making a dedicated procedure necessary to reconstruct a valid Delaunay triangulation.
To address this difficulty, we introduce a \emph{restricted conflict zone} in \(\H\) for a chosen lift of \(p\).
This restricted zone contains only a bounded number of lifts of any given point of \(\S\) and is proved to be star-shaped.
These properties are the key ingredients that make our generalization of the Bowyer algorithm possible.

\begin{figure}[!ht] \centering \includegraphics[scale=1,page=24]{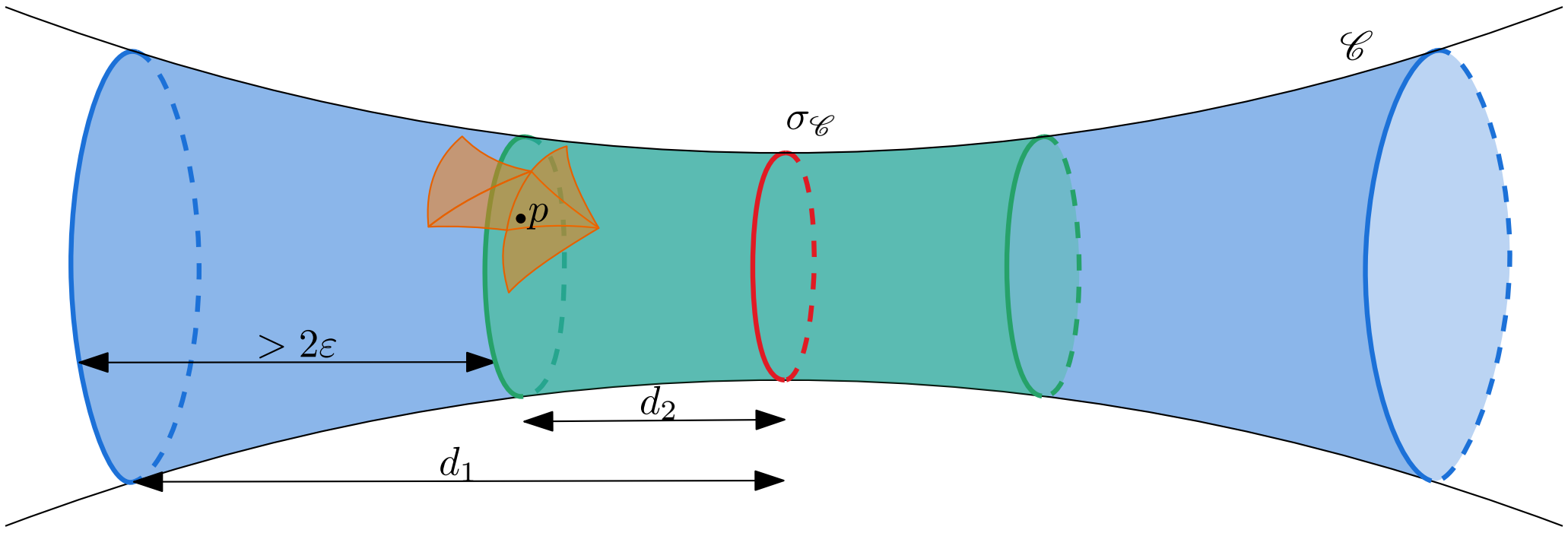}
\caption{Illustration of Proposition~\ref{prop:distance from collar to
    2eps-collar} and Corollary~\ref{coro:conflicting included in collar}.
  Blue part: collar $\mathcal{C}$. Green part: $4\varepsilon$-thin part. Orange part: conflict zone of the point $p$ within the $4\varepsilon$-thin part.}
	\label{fig:collar thin parts}
\end{figure}

Our first result is that 
the conflict zone of $p$ is entirely contained within its collar
\( \mathcal{C} \), see Figure~\ref{fig:collar thin parts}.

\begin{proposition}\label{prop:distance from collar to 2eps-collar}
  Consider a collar $\mathcal{C}$ such that $\systole_{\mathcal{C}}$
  is no longer than $2\arcsinh(1)$.  Let $d_1$ be the distance between the
  boundary of $\mathcal{C}$ and $\systole_{\mathcal{C}}$, and $d_2$ the distance
  between the $4 \varepsilon$-thick part and $\systole_{\mathcal{C}}$. If
  $\varepsilon$ is smaller than $\frac{1}{4} \ln(3)$ then
  $d_1 - d_2 > 2 \varepsilon$.
\end{proposition}

\begin{proof}
	We have $4 \varepsilon < \ln(3) < 2 \arcsinh(1)$ so that
	$4\varepsilon$-collar is included in the collar and $d_1$ and $d_2$ are
	given by Theorem~\ref{thme:collar thme}. Then,
	\[ d_1 - d_2 = \arcsinh \left( \frac{1}{\sinh \left( \frac{\systole_{\mathcal{C}}}{2} \right)} \right) - \arccosh \left( \frac{\sinh (2 \varepsilon)}{\sinh \left( \frac{\systole_{\mathcal{C}}}{2} \right)} \right). \]
	Use the fact that $\arccosh(x) = \ln \left( x + \sqrt{x^2 - 1} \right) =
	\ln(x) + \ln \left( 1 + \sqrt{1 - \frac{1}{x^2}} \right)$ for $x > 1$
	and $\arcsinh(x) = \ln \left( x + \sqrt{x^2 + 1} \right) =
	\ln(x) + \ln \left( 1 + \sqrt{1 + \frac{1}{x^2}} \right)$ for a real $x$, then
	\begin{align*}
		d_1 - d_2 &= \ln \left( \frac{1}{\sinh \left( \frac{\systole_{\mathcal{C}}}{2} \right)} \right)
		+  \ln \left( 1 + \sqrt{1 + \sinh \left( \frac{\systole_{\mathcal{C}}}{2} \right)^2} \right)
		- \ln \left( \frac{\sinh(2 \varepsilon)}{\sinh \left( \frac{\systole_{\mathcal{C}}}{2} \right)} \right) \\
		&\hspace{7cm} - \ln \left( 1 + \sqrt{ 1 - \frac{\sinh \left( \frac{\systole_{\mathcal{C}}}{2} \right)^2}{ \sinh (2 \varepsilon)^2}} \right) \\
		&= - \ln ( \sinh(2 \varepsilon)) + \ln \left( 1 + \sqrt{1 + \sinh \left( \frac{\systole_{\mathcal{C}}}{2} \right)^2} \right) - \ln \left( 1 + \sqrt{ 1 - \frac{\sinh \left( \frac{\systole_{\mathcal{C}}}{2} \right)^2}{ \sinh (2 \varepsilon)^2}} \right).
	\end{align*}
	Thus, we have $d_1 - d_2 \geq \ln \left( \frac{1}{\sinh(2 \varepsilon)} \right) $ with equality if and only if $\systole_{\mathcal{C}} = 0$. But the systole of a compact surface is always positive then  $d_1 - d_2 > \ln \left( \frac{1}{\sinh(2 \varepsilon)} \right) $. \\
	To conclude, it is sufficient to prove that $\ln \left( \frac{1}{\sinh(2 \varepsilon)} \right) \geq 2 \varepsilon$. It is equivalent to $1 \geq \sinh(2 \varepsilon) \exp(2 \varepsilon)$ which is equivalent to $\frac{1}{4} \ln(3) \geq \varepsilon$.
\end{proof}

\begin{corollary}\label{coro:conflicting included in collar}
  Let $\varepsilon \in \left( 0, \frac{1}{4} \ln(3) \right)$ and $p$ be a point
  in the $4 \varepsilon$-thin part of a collar $\mathcal{C}$. Then,
  the conflict zone of $p$ is included in $\mathcal{C}$.
\end{corollary}

\begin{proof}
  Let $\tilde{p}$ be a lift of $p$ and $\tilde{t}$ be a triangle in conflict
  with $\tilde{p}$. By definition, the circumscribed disk $\tilde{ D}$
  of $\tilde{t}$ contains $\tilde{p}$. Suppose that
  $\rho( \tilde{ D } )$ is not included in $\mathcal{C}$ then
  $\rho( \tilde{ D})$ has a point in $S\setminus \mathcal{C}$ and in
  the $4 \varepsilon$-thin part. Proposition~\ref{prop:distance from collar
    to 2eps-collar} implies that the diameter of $\tilde{D}$ is
  larger than $2 \varepsilon$. Hence, we can find a disk $\tilde{ D'}$
  of diameter $\varepsilon$ included in $\tilde{ D}$ and whose
  projection $\rho ( \tilde{ D'} )$ is included in the
  $4 \varepsilon$-thick part and in $\mathcal{C}$. However, the set of vertices
  of the Delaunay triangulation is also an $\varepsilon$-covering of the
  $4\varepsilon$-thick part, then $\rho( \tilde{ D'})$ is nonempty thus
  $\tilde{ D'}$ is nonempty and therefore $ \tilde{ D}$ is
  nonempty.
\end{proof}

We now detail the structure of
$\rho^{-1}(\mathcal{C})$ for a given collar $\mathcal{C}$ of systole
$\systole_{\mathcal{C}}$ and set some notation.
The set of lifts of $\systole_{\mathcal{C}}$ consists of a family of geodesic
lines in $\H$. Let $\Delta$ be one such line that is the axis of a primitive
translation $T$ in the isometry group of the surface. For $\varepsilon > 0$, we
define the \emph{$\varepsilon$-banana with axis $\Delta$} as the lift of the
$\varepsilon$-collar containing $\Delta$. Equivalently, it is the region bounded
by the two hypercycles at distance
$\arccosh\!\left( \frac{\sinh (\varepsilon / 2)}{\sinh (\systole_{\mathcal{C}} /
    2)} \right)$ from $\Delta$.  In the Poincaré disk model, this region
visually resembles a banana, which motivates the terminology. By extension, we
also refer to the lift of the entire collar as a \emph{banana}.  We can now
reformulate Corollary~\ref{coro:conflicting included in collar} in the universal
cover.
\begin{corollary}\label{coro:conflicting included in collar v.univ cover}
  Let $\Delta$ be a geodesic line such that $\rho(\Delta)$ is the systole of a
  collar $\mathcal{C}$. Let
  $\varepsilon \in \left( 0, \frac{1}{4}\ln(3) \right)$ and $\tilde{p}$ be a
  point in the $4\varepsilon$-banana of axis $\Delta$. Then, the conflict zone
  of $\tilde{p}$ is included in the banana of axis $\Delta$.
\end{corollary}

To a lift $\tilde{x}$ of a point of a collar $\mathcal{C}$, we associate a banana $\mathcal{B}$, that comes with a geodesic axis $\Delta$ and a translation $T$. We denote by $\mathcal{H}_{\tilde{x}} \subset \mathcal{B}$ the hypercycle of axis $\Delta$ that contains $\tilde{x}$.
We introduce the orthogonal projection onto $\Delta$, denoted
$\proj : \H \longrightarrow \Delta.$
The map $\proj$ commutes with both $T$ and $T^{-1}$. Indeed, for any point $\tilde{y} \in \H$, the geodesic segment joining $\tilde{y}$ to $\proj(\tilde{y})$ is orthogonal to $\Delta$. Since $T$ is an isometry preserving $\Delta$ (as its axis), it maps this orthogonal segment to the segment joining $T(\tilde{y})$ to $T \circ \proj(\tilde{y})$, which is therefore also orthogonal to $\Delta$.
On the other hand, the segment joining $T(\tilde{y})$ to $\proj \circ T(\tilde{y})$ is, by definition, orthogonal to $\Delta$. Thus the points
$T \circ \proj(\tilde{y})$ and $\proj \circ T(\tilde{y})$
lie on $\Delta$ and belong to the same orthogonal geodesic through
$T(\tilde{y})$. Hence they coincide and we conclude that
$T \circ \proj = \proj \circ T$.

\begin{figure}[!ht]
  \centering \includegraphics[scale=1, page=2]{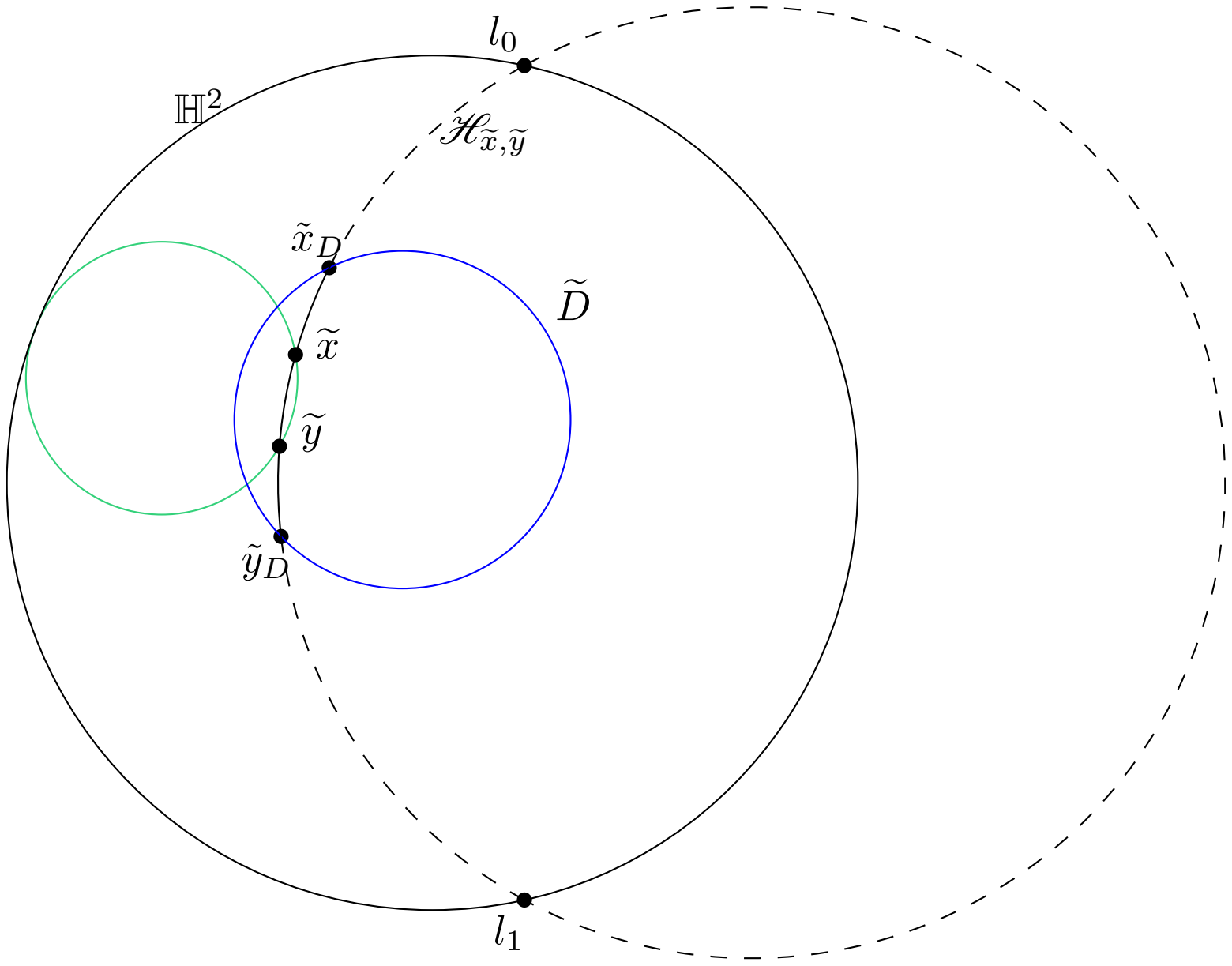}
  \caption{Illustration for Lemma~\ref{lem:arc hypercycle included in circle}.}
  \label{fig:arc hypercycle included in circle}
\end{figure}

Our second result is that the conflict zone of a point $\tilde{x}$ in a
$4\varepsilon_0$-banana is contained within a region bounded by the two geodesic
lines orthogonal to the axis of the banana and passing through $T(\tilde{x})$
and $T^{-1}(\tilde{x})$ respectively.  We use the following classical lemma that
we prove for completeness and illustrate
in figure~\ref{fig:arc hypercycle included in circle}.

\begin{lemma}\label{lem:arc hypercycle included in circle}
  Let $\tilde{D}$ be a closed disk and $\tilde{x},\tilde{y}$ two
  distinct points in $\tilde{D}$ then all hypercycle-arcs or
  horocycle-arcs from $\tilde{x}$ to $\tilde{y}$ are contained in
  $\tilde{D}$.
\end{lemma}

\begin{proof}
  Let $\mathcal{H}_{\tilde{x},\tilde{y}}$ be a hypercycle or a horocycle passing
  through $\tilde{x}$ and $\tilde{y}$. In the Poincaré disk,
  $\mathcal{H}_{\tilde{x},\tilde{y}}$ is a part of a line or a circle that
  intersects the boundary of the Poincaré disk in two points $l_0$ and $l_1$,
  which may coincide if $\mathcal{H}_{\tilde{x},\tilde{y}}$ is a horocycle (see
  Figure~\ref{fig:arc hypercycle included in circle}). Then,
  $\mathcal{H}_{\tilde{x},\tilde{y}}$ intersects $\partial \tilde{D}$
  at two distinct points ${\tilde{x}}_{D}$ and ${\tilde{y}}_{D}$ from $\tilde{x}$ to
  $l_0$ and from $\tilde{y}$ to $l_1$ respectively.
  $\mathcal{H}_{\tilde{x},\tilde{y}}$ is divided into three disjointed parts, one of which
  is included in $\tilde{D}$ : a part from $l_0$ to ${\tilde{x}}_{D}$, a
  second from ${\tilde{x}}_{D}$ to ${\tilde{y}}_{D}$ containing $\tilde{x}$ and
  $\tilde{y}$, and a third from ${\tilde{y}}_{D}$ to $l_1$. Necessarily the first
  and third parts are outside of $\tilde{D}$ and then the second is
  included in it. This concludes because the
  $\mathcal{H}_{\tilde{x},\tilde{y}}$-arc from $\tilde{x}$ to $\tilde{y}$ is
  included in it.
\end{proof}

\begin{theorem} \label{thme:localisation of tilde y} Let $T$ be a translation
  associated to a banana $\mathcal{B}$ and let $\tilde{x}$ and
  $\tilde{y}$ be two points in $\mathcal{B}$  projecting on distinct points
  of $\S$. If the segment $[\tilde{x}, \tilde{y}]$ is an edge of a Delaunay
  triangulation then $\tilde{y}$ lies between the geodesic lines
  $(T(\tilde{x}), \proj (T(\tilde{x})))$ and
  $(T^{-1}(\tilde{x}), \proj (T^{-1}(\tilde{x})))$.
\end{theorem}

\begin{figure}[!ht]
	\centering
	\includegraphics[scale=1, page=3]{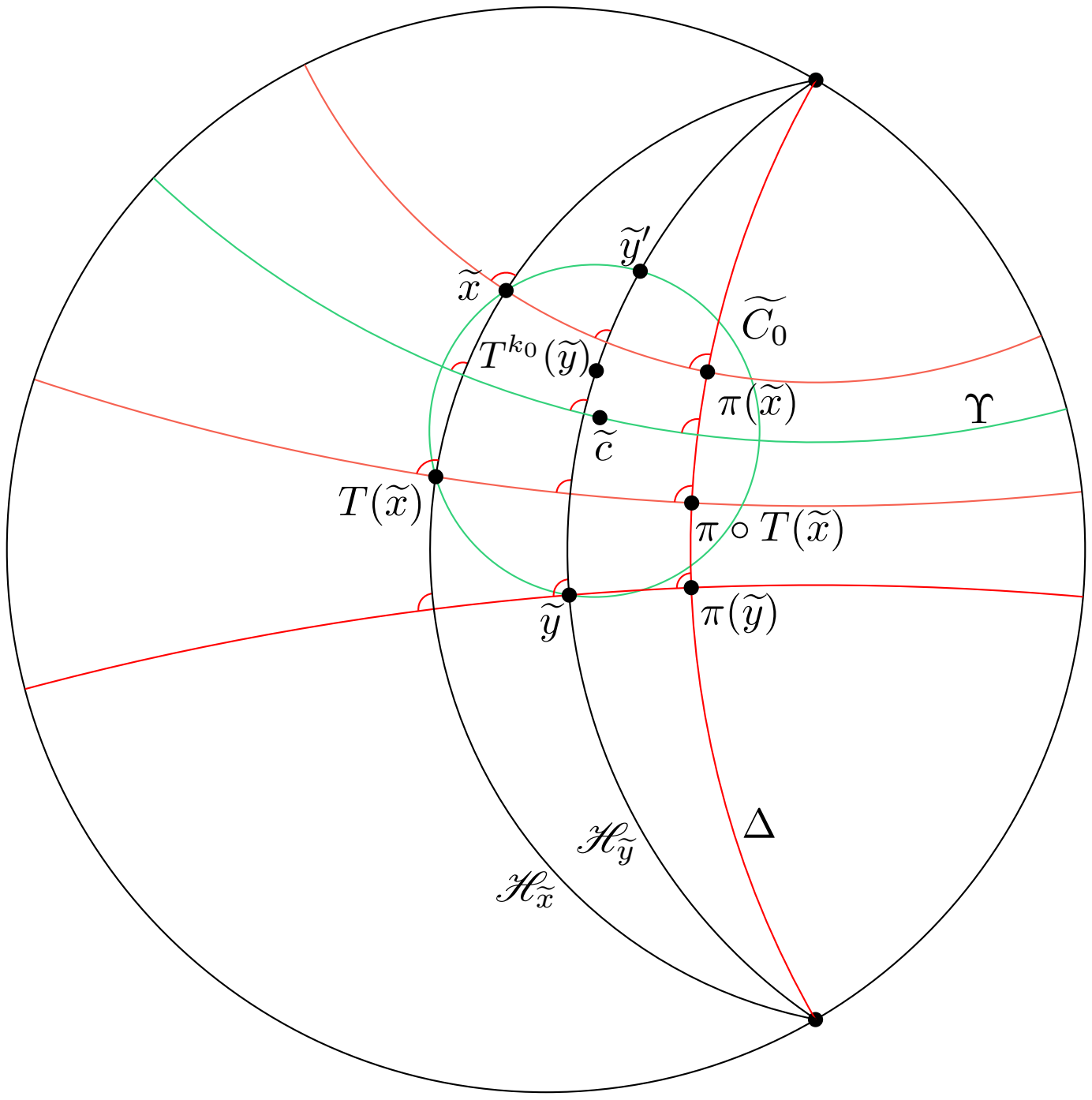}
	\caption{The red geodesic line $\Delta$ is the axis of the translation
          $T$ and the green line $\Upsilon$ is the bisector of
          $[\tilde{x}, T(\tilde{x})]$. The hypercycles of axis $\Delta$ passing
          through $\tilde{x}$ and $\tilde{y}$ are denoted
          $\mathcal{H}_{\tilde{x}}$ and $\mathcal{H}_{\tilde{y}}$
          respectively. The green circle $\tilde{{C_0}}$, centered at
          $\tilde{c}$, is the circumcircle of $\tilde{x}, T(\tilde{x})$ and
          $\tilde{y}$.}
	\label{fig:demo DL T(x) et T(y)}
\end{figure}

\begin{proof}
  Assume, by contradiction, that $\proj\bigl(T(\tilde{x})\bigr)$ lies in the
  open segment $\bigl(\proj(\tilde{x}),\;\proj(\tilde{y})\bigr)$ (the case where
  $\proj\bigl(T^{-1}(\tilde{x})\bigr)$ is in this segment is similar).  We shall
  prove that every circle admitting $[\tilde{x},\tilde{y}]$ as a chord is
  nonempty. We first consider the circumdisk $\tilde{{{C}_0}}$ of the
  triangle $\tilde{x} T(\tilde{x}) \tilde{y}$. It is possible that the
  circumdisk of a given triangle is not well defined. Geometrically, this
  case corresponds to a circumdisk that reaches infinity. In this case, the
  triangle cannot be in any Delaunay triangulation since its circumdisk contains
  infinitely many points (See~\cite{despre_flipping_2020} for more details).

We now consider the case where $\tilde{{{C}_0}}$ exists in $\H$, see
Figure~\ref{fig:demo DL T(x) et T(y)}. Since $T$ is the
translation of a collar ${\mathcal{C}}$, the sequence $(\proj \circ T^m(\tilde{y}))_{m \in \Z}$ is a
$\systole_{\mathcal{C}}$-net of the axis $\Delta$ (with the induced
metric). Moreover, as
$d_h(\proj (\tilde{x}), \proj \circ T(\tilde{x})) = \systole_{\mathcal{C}}$,
there exists one integer $k_0$ such that
$\proj \circ T^{k_0}(\tilde{y}) \in \left[ \proj (\tilde{x}), \proj \circ
  T(\tilde{x}) \right)$.  Let $\Upsilon$ be the perpendicular bisector of the
segment $[\tilde{x}, T(\tilde{x})]$. In particular, the objects
$\Delta, \mathcal{H}_{\tilde{x}}, \mathcal{H}_{\tilde{y}}$ and
$\tilde{C_0}$ are invariant under reflection across the axis
$\Upsilon$, this reflection maps $\tilde{y}$ to $\tilde{y'}$, the second
intersection point between $\tilde{C_0}$ and $\mathcal{H}_{\tilde{y}}$,
and we have
$[\proj (\tilde{x}), \proj \circ T(\tilde{x})] \subseteq [\proj (\tilde{y}'),
\proj ({\tilde{y}})] $.  By Lemma~\ref{lem:arc hypercycle included in circle}, we
deduce that the hypercycle-arc of $\mathcal{H}_{\tilde{y}}$ from $\tilde{y}'$ to
$\tilde{y}$ is contained in the disk bounded by $\tilde{C_0}$. Since
$\proj \circ T^{k_0}(\tilde{y})$ belongs to
$[\proj (\tilde{x}), \proj \circ T(\tilde{x}))$, which in turn is contained in
$[\proj (\tilde{y}'), \proj ({\tilde{y}})] $, it follows that
$T^{k_0}(\tilde{y}) $ lies on this hypercycle-arc and thus it belongs to the
 disk bounded by $\tilde{C_0}$.

The segment $[\tilde{x}, \tilde{y}]$ cuts the disk bounded by $\tilde{C}_0$ into
two parts $P_0$ and $P_1$, the first containing $T(\tilde{x})$ on its boundary
and the other containing either $T^{k_0}(\tilde{y})$ or infinitely many
points. Then, if a circle $\tilde{C}$ admitting $[\tilde{x},\tilde{y}]$ as a
chord is different from $\tilde{C}_0$, it bounds a disk $\tilde{D}$ (or an
infinite region) that strictly contains either $P_0$ or $P_1$. If $\tilde{D}$
contains $P_0$ then it contains $T(\tilde{x})$ and if it contains $P_1$, it
contains either $T^{k_0}(\tilde{y})$ or infinitely many points. Then, in all
cases $\tilde{D}$ is nonempty and $[\tilde{x}, \tilde{y}]$ cannot be a Delaunay
edge.
\end{proof}

\begin{figure}[!ht]
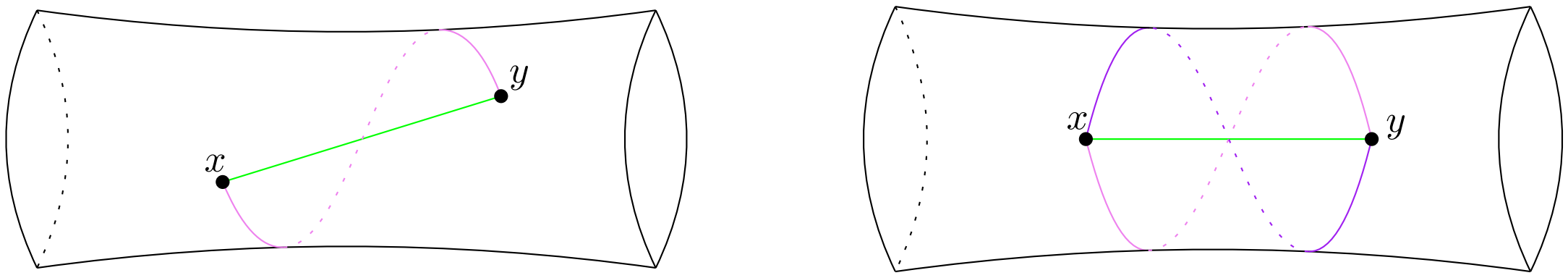

    \begin{minipage}[c]{.48\linewidth}
        \centering
        \includegraphics[scale=1, page=6]{ipe_dessins.pdf}
    \end{minipage}
    \hfill%
    \begin{minipage}[c]{.48\linewidth}
        \centering
        \includegraphics[scale=1, page=7]{ipe_dessins.pdf}
    \end{minipage}
    \caption{Possible Delaunay edges in a collar. The green segment is the shortest
      geodesic between the two points. Left: the second shortest geodesic, shown
      in pink, is unique. Right: There are two second shortest geodesics.}
    \label{fig:aretes dans collier}
\end{figure}

Theorem~\ref{thme:localisation of tilde y} shows that a lift $\tilde{x}$ of a
point $x$ in a collar $\mathcal{C}$ can only be connected to the ``nearest''
lifts (within the banana) of another point $y$ in the same collar. An edge of a
Delaunay triangulation connecting $x$ and $y$ is thus one of the two (or three
if the orthogonal projection of $x$ onto $\systole_{\mathcal{C}}$ coincides with
that of $y$) shortest geodesics connecting these two points, see
Figure~\ref{fig:aretes dans collier}.

\begin{figure}[!ht]
	\centering
	\includegraphics[scale=1, page=5]{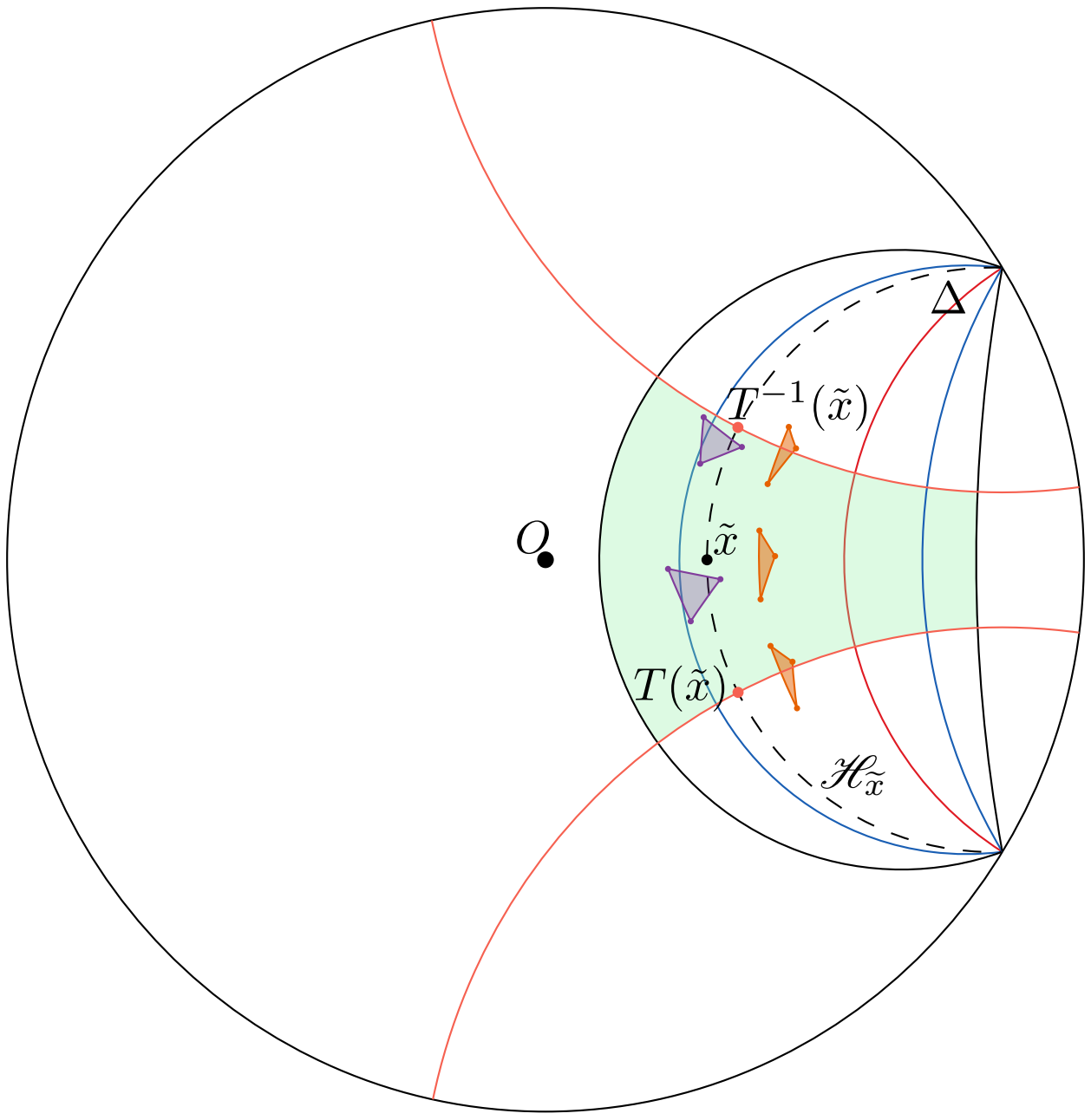}
	\caption{A banana (resp. $4\varepsilon$-banana) of axis $\Delta$ and its
          boundary in black (resp. in blue). The hypercycle passing through
          $\tilde{x}$ is denoted $\mathcal{H}_{\tilde{x}}$.   The orange
          (resp. purple) triangles are copies of a triangle in conflict with
          $\tilde{x}$. The restricted
          conflict zone of $\tilde{x}$ is the set of triangles in conflict with $\tilde{x}$
          with at least one vertex included in the green region.}
	\label{fig:banana and conficting triangles}
\end{figure}

\begin{corollary}\label{coro:lift en conflict RZ}
	Let $\tilde{x}$ be a point in a banana and $\tilde{t}$ be a triangle in conflict with $\tilde{x}$, then there is a copy of $\tilde{t}$ in conflict with $\tilde{x}$ having a vertex in the region between the geodesics lines $(T(\tilde{x}), \proj (T(\tilde{x})))$ and $(T^{-1}(\tilde{x}), \proj (T^{-1}(\tilde{x})))$.
\end{corollary}

\begin{proof}
  Let $X := \{ T^k(\tilde{x}) \in \H \ |\ k \in \Z \text{ and $T^k(\tilde{x})$
    is in conflict with } \tilde{t} \}$, since $\tilde{t}$ is in conflict with
  $\tilde{x}$ and the circumdisk of $\tilde{t}$ is compact, it follows that $X$
  is a finite, non-empty set. Let $\tilde{v}$ be a vertex of $\tilde{t}$,
  applying Lemma~\ref{lem:disque vide 1pt}, there exists $\tilde{x_0} \in X$
  such that the segment $[\tilde{x_0}, \tilde{v}]$ is included in an empty
  disk. Then this segment belongs to the Delaunay triangulation. Let $n_0 \in \Z$ be an
  integer such that $T^{n_0}(\tilde{x_0}) = \tilde{x}$, in particular
  $T^{n_0}(\tilde{t})$ is in conflict with $T^{n_0}(\tilde{x_0}) = \tilde{x}$
  and $T^{n_0}([\tilde{x_0}, \tilde{v}]) = [\tilde{x}, T^{n_0}(\tilde{v})]$ is
  an edge of the Delaunay triangulation. By Theorem~\ref{thme:localisation of
    tilde y}, we deduce that $T^{n_0}(\tilde{v})$ is in the region between the
  geodesics lines $(T(\tilde{x}), \proj (T(\tilde{x})))$ and
  $(T^{-1}(\tilde{x}), \proj (T^{-1}(\tilde{x})))$, completing the proof.
\end{proof}

The previous corollary motivates the definition of the \textit{restricted
  conflict zone of} $\tilde{x}$ as the region that contains all triangles of the
conflict zone of $\tilde{x}$ that have at least one vertex is in the region
bounded by lines $(T(\tilde{x}), \proj (T(\tilde{x})))$ and
$(T^{-1}(\tilde{x}), \proj (T^{-1}(\tilde{x})))$, see Figure~\ref{fig:banana and
  conficting triangles}.

\begin{theorem} \label{prop:restrict conflict zone is *shaped}
The restricted conflict zone of $\tilde{x}$ is star-shaped at $\tilde{x}$ in
  $\H$.
\end{theorem}

\begin{proof}
  By contradiction, assume that there exists a point $\tilde{y}$ in the
  restricted conflict zone of $\tilde{x}$ such that the segment
  $\tilde{s} = [\tilde{x}, \tilde{y}]$ is not entirely contained in the
  restricted conflict zone of $\tilde{x}$, see Figure~\ref{fig:demo *shaped
    RZ}. The segment $\tilde{s}$ crosses a sequence of triangles
  $\tilde{t}_0, \tilde{t_1}, \dots, \tilde{t}_k$, ordered from $\tilde{x}$ to
  $\tilde{y}$ along $\tilde{s}$, all contained in the (full) conflict zone of
  $\tilde{x}$ by Theorem~\ref{prop: conflict zone is *shaped}.  Thus, there
  exists an index $i$ such that $\tilde{t}_i$ is not contained in the region
  bounded by the lines $T^+:=(T(\tilde{x}), \proj (T(\tilde{x})))$ and
  $T^-:=(T^{-1}(\tilde{x}), \proj (T^{-1}(\tilde{x})))$. We choose $i$ maximal
  with this property. By symmetry, without loss of generality, we assume that
  $\tilde{t}_i$ is separated from $\tilde{x}$ by the line $T^+$ and we call
  $\mathcal{R}$ the half space bounded by $T^+$ and containing $\tilde{x}$.
  Note that $i < k$, since the triangle containing $\tilde{y}$ lies in the
  restricted conflict zone.  The triangles $\tilde{t}_i$ and $\tilde{t}_{i+1}$
  share an edge crossed by $\tilde{s}$, and this edge lies outside
  $\mathcal{R}$. Therefore, $\tilde{t}_{i+1}$ has one vertex $\tilde{v}_0$
  inside $\mathcal{R}$ and two vertices $\tilde{v}_1$ and $\tilde{v}_2$ outside
  $\mathcal{R}$. Let $\tilde{C}$ denote the circumcircle of $\tilde{t}_{i+1}$. Since
  $\tilde{t}_{i+1}$ lies in the conflict zone of $\tilde{x}$, the point
  $\tilde{x}$ lies in the interior of $\tilde{C}$.  The line supporting $\tilde{s}$ cuts
  $\tilde{C}$ at two points, $\tilde{x}'$ and $\tilde{x}''$ appearing on $\tilde{s}$ in
  the order $\tilde{x}',\ \tilde{x},\ \tilde{x}''$. In the circular order around
  $\tilde{C}$, the points appear in the order
  $\tilde{v}_0,\ \tilde{v}_1,\ \tilde{x}',\ \tilde{v}_2$ since $\tilde{s}$
  enters the triangle $\tilde{t}_{i+1}$ through its edge
  $(\tilde{v}_1,\tilde{v}_2)$. This leads to a contradiction since $\tilde{v}_0$
  and $\tilde{x}'$ are in $\mathcal{R}$ and $\tilde{v}_1$ and $\tilde{v}_2$ are
  not, but the line $T^+$ cannot separate the four points this way.
\end{proof}

\begin{figure}[!ht]
    \centering
    \includegraphics[scale=1, page=23]{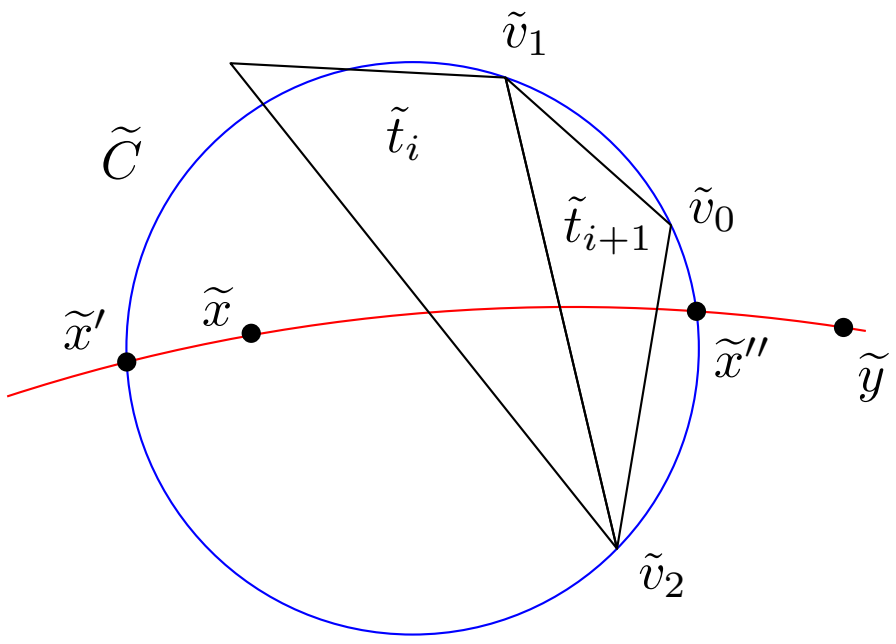}
    \caption{Illustration for the proof of Theorem~\ref{prop:restrict conflict zone is *shaped}.}
    \label{fig:demo *shaped RZ}
\end{figure}

\begin{corollary}\label{prop:restrict conflict zone is a disk}
	The restricted conflict zone of $\tilde{x}$ is a topological ball in $\H$.
\end{corollary}

%%%%%%%%%%%%%%%%%%%%%%%%%%%%%%%%%%%%%%%%%%%%%%%%%%%%%%%%%%%%%%%%%%%%%%%%%%%%%%%%%%%%
%%%%%%%%%%%%%%%%%%%%%%%%%%%%% Section 3 %%%%%%%%%%%%%%%%%%%%%%%%%%%%%%%%%%%%%%%%%%%%
%%%%%%%%%%%%%%%%%%%%%%%%%%%%%%%%%%%%%%%%%%%%%%%%%%%%%%%%%%%%%%%%%%%%%%%%%%%%%%%%%%%%
\section{Hyperbolic Bowyer-Watson Algorithm} \label{sec:Algorithm}

%%%%%%%%%%%%%%%%%%%%%%%%%%%%%%%%%%%%%%%%%%%%%%%%%%%%%%%%%%%%%%%%%%%%%%%%%%%%%%%%%%%%
%%%%%%%%%%%%%%%%%%%%%%%%%%%%%%%%%%%%%%%%%%%%%%%%%%%%%%%%%%%%%%%%%%%%%%%%%%%%%%%%%%%%
\subsection{Algorithm}

\begin{algorithm}[!ht]
  \caption{Bowyer-Watson hyperbolic surface Delaunay triangulation
  } \label{alg:BW for DL hyp Surf}

  \KwIn{A Delaunay triangulation $DT(b)$ on a single vertex $b$ of a hyperbolic
    surface $\S$, $b\notin 4\varepsilon_0$-thin part with
    $\varepsilon_0 = \ln(2)/8$ and a finite point set $\P$ on $\S$.}

  \KwOut{A Delaunay triangulation on $\S$ of $\P$ and the dummy
    points $\dummy$.}

  $DT(\dummy)=$ Algorithm~\ref{alg:Thin/thick-dummy}($DT(b))$

\For{$p \in \P$}{
    \textbf{(a)} Find a Delaunay triangle $\delta$  containing $p$. \\

\textbf{(b)}
  If all vertices of the $\delta$ are labeled [Thick] then label $p$ by
  [Thick];

  \quad Else at least one vertex is labeled [thin,$\Delta$,T],

  \quad\quad if $d_h(\rep{p},T(\rep{p})\leq 4\varepsilon_0$ then label $p$ by
  [thin, $\Delta, T$], and else by [Thick].

\uIf{$p$ is labeled [Thick]}{
      \textbf{(c)} Compute the conflict zone of $\rep{p}$.\\ % (see Figure~\ref{fig:algo in thick part}). \\
      \textbf{(d)} Insert $p$ and update the Delaunay triangulation with the
      classical strategy of the Bowyer-Watson algorithm. \\
    }\uElse($p$ is labeled [thin, $\Delta$, T]){
      \textbf{(e)} Compute the restricted conflict zone of $\rep{p}$.\\ 
      \textbf{(f)} Insert $p$ and update the Delaunay triangulation  handling possible conflicts involving  $T(\rep{p})$ and $T^{-1}(\rep{p})$. \\
    }
  }
\end{algorithm}

We now detail Algorithm~\ref{alg:BW for DL hyp Surf}. We refer the reader to Appendix~\ref{sec:Illustration} for an illustration of the two different insertion
steps. In the first step, Algorithm~\ref{alg:Thin/thick-dummy} computes the set
$\dummy$ of dummy points together with its Delaunay triangulation. In addition,
vertices are labeled with respect to the $4\e_0$-thin/thick decomposition.
\begin{description}
\item[Step (a) :] A Delaunay triangle $\delta$ containing $p$ is found by
  checking if $\rep{p}$ belongs to one of the, at most three, lifts of each
  triangle using the orientation predicate.

\item[Step (c) :] The computation of the conflict zone $C_p$ of $\rep{p}$ works
  similarly as in the classical Bowyer algorithm using a DFS from
  ${\delta}$. The only difference is that the triangulation is locally lifted
  around $\rep{p}$ in $\H$. We store the edges on the boundary of $C_p$ in a
  list $L_p$. We add in a queue, $Q$, the lifts of the three triangles adjacent
  to $\delta$ with their common edge to the lift of $\delta$ that contains
  $\rep{p}$. For each triangle-edge pair $(\rep{t},\tilde{s})$ in $Q$, let
  $\gamma_t$ be the
  isometry that glues $\rep{t}$ along
  $\tilde{s}$.
  If $\gamma_t(\rep{t})$ is not in conflict with $\rep{p}$, record the edge
  $\tilde{s}$ in $L_p$; otherwise $\gamma_t(\rep{t})$ is in conflict with
  $\rep{p}$, then add
  $\rep{t}$ in $C_p$, and push the couples of the form
  $(\rep{t'}, \gamma_t(\tilde{s'}))$ to the queue $Q$ where $t'$ is an adjacent
  unprocessed triangle of $t$ and $\tilde{s'}$ is the lift of the edge of $t$ in
  common with $t'$ that belong to $\gamma_t(\rep{t})$.

\item[Step (d) :] Remove all triangles in $C_p$. Then, for each edge $\tilde{s}$
  in $L_p$, add in the triangulation the triangle $t$ such that its lift
  $\rep{t}$ includes $\tilde{s}$ as one edge and $\rep{p}$ as the opposite
  vertex.

\item[Step (e) :] First, compute $T(\rep{p})$, $T^{-1}(\rep{p})$ and the
  lines $T^+$, $T^-$ orthogonal to $\Delta$ passing through $T(\rep{p})$ and
  $T^{-1}(\rep{p})$ respectively.  The computation of the conflict zone in the
  thin part works as previously but is restricted by the lines $T^+$ and
  $T^-$. Only triangles with at least one of its vertices in the {\em restricted
  zone}, that is between the lines $T^+$ and $T^-$, are considered and an edge is
  added to the list $L_p$ only if at least one of its endpoint is in the
  restricted zone.

\item[Step (f) :] Remove all triangles in the restricted conflict zone of
  $\rep{p}$.  Consider each edge $\tilde{s} := [\tilde{v_s}, \tilde{v_s'}]$ in
  $L_p$. If exactly one of $\tilde{v_s}$ or $\tilde{v_s'}$ is in the restricted
  zone, without loss of generality we assume it is $\tilde{v_s}$, then add the
  triangle $\rep{p} \tilde{v_s} T(\rep{p})$ to the triangulation if $T^+$
  intersects the segment $[\tilde{v_s}, \tilde{v_s'}]$, otherwise add the
  triangle $\rep{p} \tilde{v} T^{-1}(\rep{p})$.  Else, $\tilde{v_s}$ and
  $\tilde{v_s'}$ are in the restricted zone, check conflicts between the
  triangle $\tilde{t}$ formed by $\tilde{s}$ and $\rep{p}$ and the points
  $T(\rep{p})$ and $T^{-1}(\rep{p})$.  If there is no conflict, this triangle is
  Delaunay and added in the triangulation.  If $T(\rep{p})$ is in conflict with
  $\tilde{t}$, determine the new Delaunay triangles by evaluating the incircle
  predicate with the four points
  $\rep{p}, T(\rep{p}), \tilde{v_1}, \tilde{v_2}$, see Figure
  \ref{fig:cross-ratio cases}.  Add triangles that contain $\rep{p}$ in the
  triangulation. The case where the triangle contains $T^{-1}(\rep{p})$ is similar.
\end{description}

%%%%%%%%%%%%%%%%%%%%%%%%%%%%%%%%%%%%%%%%%%%%%%%%%%%%%%%%%%%%%%%%%%%%%%%%%%%%%%%%%%%%
%%%%%%%%%%%%%%%%%%%%%%%%%%%%%%%%%%%%%%%%%%%%%%%%%%%%%%%%%%%%%%%%%%%%%%%%%%%%%%%%%%%%
\subsection{Correctness and Termination}
\label{sec:correctness}
The parameter $\varepsilon_0$ is small enough to use
Algorithm~\ref{alg:Thin/thick-dummy} and all results in
Section~\ref{sec:conflict zone 4eps-thin part}. The termination is clear and for the correctness it is
sufficient to prove that, at each insertion of a point $p$, we compute the
Delaunay triangulation of the current point set.

If \textbf{$p$ is in the $4\varepsilon_0$-thick part}, the correctness follows
from the correctness of the classical Bowyer algorithm in $\H$
(Section~\ref{subsec:bowyer algo}) and Theorem~\ref{thme:au plus un releve de p
  par disque}. Indeed, we have to prove that the created triangles belong to the
Delaunay triangulation with $p$ added. Recall that a new triangle is formed by
an edge on the boundary of the conflict zone and $\rep{p}$. The only thing that
would prevent such a triangle from being Delaunay is when its circumdisk
contains another copy of $\rep{p}$ and this cannot occur thanks to
Theorem~\ref{thme:au plus un releve de p par disque}.

Otherwise, \textbf{$p$ is in the $4 \varepsilon$-thin part} and the conflict
zone of a lift $\rep{p}$ may contain other lifts of $p$.  By
Corollary~\ref{prop:restrict conflict zone is a disk}, the restricted conflict
zone $C_p$ is still a topological ball in $\H$ thus the DFS algorithm visits all
triangles in the restricted conflict zone.
By Corollary~\ref{coro:lift en conflict RZ}, every triangle in the conflict zone
of $\rep{p}$ has a copy in conflict with $\rep{p}$ in $C_p$.
Thus, removing all triangles in $C_p$
is the same as removing all triangles in the conflict zone of $\rep{p}$.

By Theorem~\ref{thme:localisation of tilde y}, every new Delaunay edge from
$\rep{p}$ has its other endpoint between the lines $T^+$ and $T^-$, thus it is
enough to consider triangles in conflict that have at least one vertex in the
restricted zone, that is between $T^+$ and $T^-$.  In addition, each new
Delaunay triangle with vertex $p$ has a lift with vertex $\rep{p}$ in $\H$.
We cannot connect $\rep{p}$ to every vertex in the restricted zone of a triangle
in $C_p$
because we could create triangles in conflict with $T(\rep{p})$ or
$T^{-1}(\rep{p})$. Let $\tilde{s} = [\tilde{v_1}, \tilde{v_2}]$ be an edge on
the boundary of $C_p$.

{\bf Case 1:}  $\tilde{s}$ is in the restricted zone.
%%%%%%%%%%%%%%%%%%%%%%%%%
We check conflicts between the triangle $\tilde{t}$ formed by $\tilde{s}$ and
$\rep{p}$ and the points $T(\rep{p})$ and $T^{-1}(\rep{p})$.

\begin{figure}[!t]
  \centering \includegraphics[scale=1, page=22]{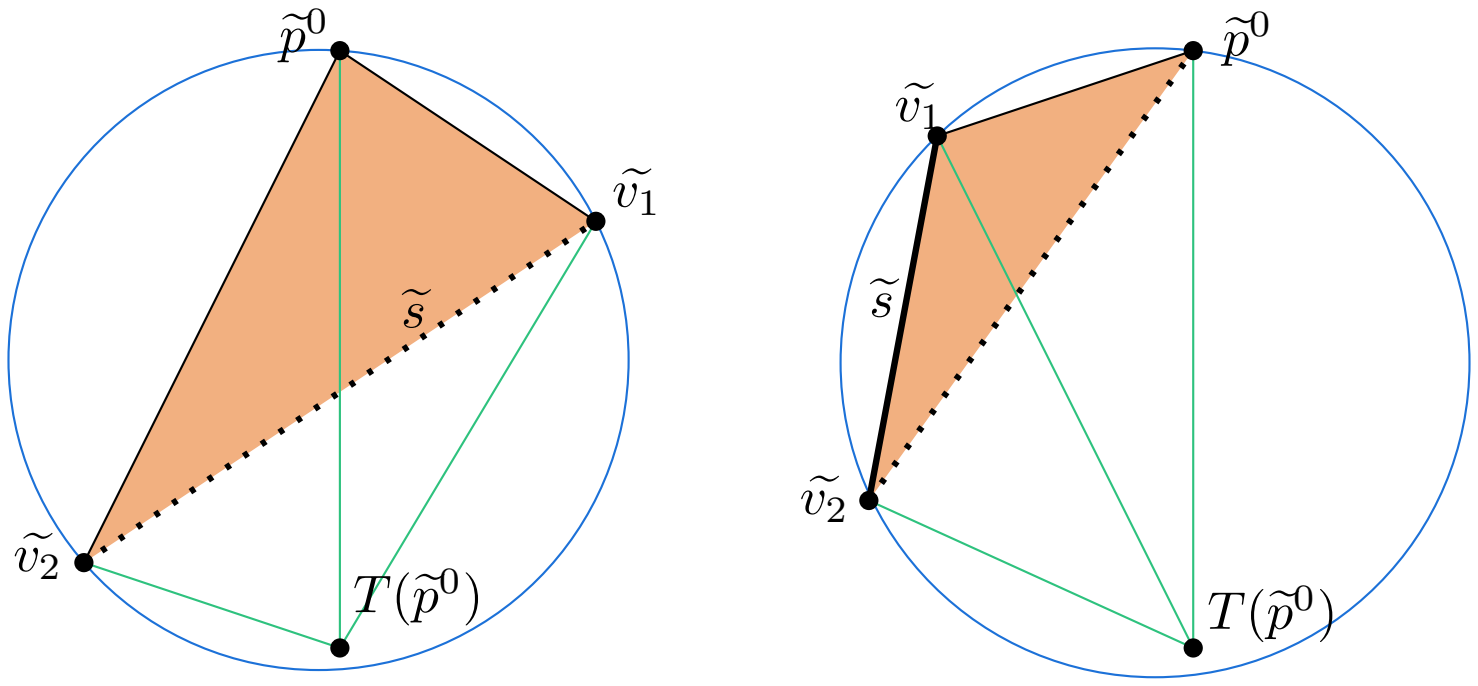}
  \caption{The two possible configurations, up to swapping $\tilde{v_1}$ and $\tilde{v_2}$,
     of the triangle $\rep{p}\tilde{v_1}\tilde{v_2}$
    conflicting  with $T(\rep{p})$. New Delaunay edges are green and the
    deleted edge is dotted.}
  \label{fig:cross-ratio cases}
\end{figure}

If there is no conflict, this triangle does not contain any other copy of
$\rep{p}$ and is thus Delaunay.
If $T(\rep{p})$ is in conflict with $\tilde{t}$, its circumdisk contains
$T(\rep{p})$ and the segments
$[T(\rep{p}), \rep{p}]$, $[T(\rep{p}), \tilde{v_1}]$ and
$[T(\rep{p}), \tilde{v_2}]$ belong to the triangulation by Lemma
\ref{lem:disque vide 1pt}.
The new Delaunay triangles are determined by the evaluation of the incircle
predicate with the four points $\rep{p}, T(\rep{p}), \tilde{v_1}, \tilde{v_2}$,
see Figure~\ref{fig:cross-ratio cases}.

The case where the triangle contains $T^{-1}(\rep{p})$ is analogous, with $T^+$
replaced by $T^-$.

{\bf Case 2:} $\tilde{s}$ intersects $T^+$ or $T^-$.
%%%%%%%%%%%%%%%%%%%%%%%%%
Without loss of generality, we may assume that $\tilde{s}$
intersects $T^+$ and that $\tilde{v_1}$ is between $T^+$ and $T^-$. Let us show
that the triangle $\rep{p}T(\rep{p})\tilde{v_1}$ is in the Delaunay
triangulation.

The circumdisk of the triangle $\rep{p}\tilde{v_1} \tilde{v_2}$ may only contain
some copies of $\rep{p}$.
Furthermore, this circumdisk cannot be empty
otherwise the edge $[\rep{p}, \tilde{v_2}]$ would belong to the Delaunay
triangulation which is in contradiction with Theorem~\ref{thme:localisation of
  tilde y}. By hypothesis, $\tilde{v_2}$ is not on the same side of $T^+$ as
$\rep{p}$, then by Lemma~\ref{lem:arc hypercycle included in circle}, the
circumdisk of $\rep{p}\tilde{v_1} \tilde{v_2}$ necessarily contains
$T(\rep{p})$.
It follows that the circumdisk of triangle $\rep{p}T(\rep{p})\tilde{v_1}$ may
only contain some copies of $\rep{p}$.
However, by the above and
Theorem~\ref{thme:localisation of tilde y}, the vertex $\tilde{v_1}$ can only be
connected to $\rep{p}$ and $T(\rep{p})$, then the circumdisk of
$\rep{p}T(\rep{p})\tilde{v_1}$ is necessarily empty otherwise $\tilde{v_1}$
would be connected to another copy of $\rep{p}$ which is impossible.
Finally,
the triangle $\rep{p}T(\rep{p})\tilde{v_1}$ belongs to the Delaunay
triangulation.

%%%%%%%%%%%%%%%%%%%%%%%%%%%%%%%%%%%%%%%%%%%%%%%%%%%%%%%%%%%%%%%%%%%%%%%%%%%%%%%%%%%%
%%%%%%%%%%%%%%%%%%%%%%%%%%%%%%%%%%%%%%%%%%%%%%%%%%%%%%%%%%%%%%%%%%%%%%%%%%%%%%%%%%%%
\subsection{Removal of Dummy Points}

To efficiently remove a dummy point $d$ while preserving a Delaunay
triangulation, the interior of the set of triangles that have $d$ as a vertex,
denoted  $\St(d)$, must be a topological ball. In practice, one can compute the
Delaunay triangulation within a ball efficiently (using the flip algorithm for
example). Moreover, $\St(d)$ is a topological ball if and only if the boundary
of $\St(d)$ is connected, which is equivalent to the fact that there is no edge loop based at $d$.

%%%%%%%%%%%%%%%%%%%%%%%%%%%%%%%%%%%%%%%%%%%%%%%%%%%%%%%%%%%%%%%%%%%%%%%%%%%%%%%%%%%%
%%%%%%%%%%%%%%%%%%%%%%%%%%%%%%%%%%%%%%%%%%%%%%%%%%%%%%%%%%%%%%%%%%%%%%%%%%%%%%%%%%%%
\subsection{Complexity}

We consider the following elementary operations in $\H$ that have constant
complexity in the real RAM model:
\begin{itemize}
\item Computing distances in $\H$.
\item Applying an isometry to a triangle or a point.
\item Evaluating the orientation predicate, that is deciding if a point lies on
the right or left side of an oriented geodesic line.
\item Evaluating the incircle predicate, that is given three points deciding
whether a forth one is inside or outside the circumdisk of the three points.
\item Orthogonally projecting a point onto a given line.
\end{itemize}

The complexity of Algorithm~\ref{alg:Thin/thick-dummy} only depends on the genus
of the surface~\cite[Thm. III.14]{2025LanuelPhD}, which we assume constant. The
number of points in the dummy points set $\dummy$ is thus a constant. We note $n$
the cardinal of $\P$.
At the insertion of the $i$-th point, the number of triangles in the Delaunay
triangulation is denoted $F_i=O(n)$.
\begin{itemize}
\item Step~(a): Testing whether a lift of a triangle contains a point is done by
  at most three orientation predicates. Every triangle has at most three lifts,
  thus this step is in  $O(F_i)$.
\item Step~(b): Labels on points are accessed in constant time, so this step is
  in $O(1)$.
\item Step~(c): Testing $O(F_i)$ incircle predicates is in $O(F_i)$.
\item Step~(d): The number of new triangles is in $O(F_i)$ so this step is in
  $O(F_i)$.
\item  Step~(e): It is in $O(F_i)$ because computing the lines $T^+$ and $T^-$ is
  an elementary operation, and the algorithm processes each triangle a constant
  number of times.
\item Step~(f): It is in $O(F_i)$ because for each edge in the list $L_p$, the
  algorithm computes at most four incircle predicates and computes  the side
  of $T^+$ and $T^-$ its endpoints lie, and these are $O(1)$ operations.
\end{itemize}
To conclude, each insertion takes $O(F_i) = O\left( n \right)$ time. Summing
over all $i$, the algorithm takes $O \left( n^2 \right)$ time.

%%%%%%%%%%%%%%%%%%%%%%%%%%%%%%%%%%%%%%%%%%%%%%%%%%%%%%%%%%%%%%%%%%%%%%%%%%%%%%%%%%%%
%%%%%%%%%%%%%%%%%%%%%%%%%%%%% Section  %%%%%%%%%%%%%%%%%%%%%%%%%%%%%%%%%%%%%%%%%%%%%
%%%%%%%%%%%%%%%%%%%%%%%%%%%%%%%%%%%%%%%%%%%%%%%%%%%%%%%%%%%%%%%%%%%%%%%%%%%%%%%%%%%%
\section{Illustration of the Algorithm}\label{sec:Illustration}
\subsection{Insertion in the Thick Part}

The following is a description of the insertion of a point $p$ in the
$4\varepsilon_0$-thick part, it is illustrated in the Figure~\ref{fig:algo in thick
  part}. We denote by $\tilde{s_{i,j}}$ the edge of the triangle $\tilde{t_i}$
in common with the triangle $\tilde{t_j}$. Note that $\tilde{s_{i,j}}$ and
$\tilde{s_{j,i}}$ may be different in our data structure (the first one belongs
to $\tilde{t_i}$ and the second to $\tilde{t_j}$) but there exists an isometry
in $\Gamma$ that maps $\tilde{s_{i,j}}$ to $\tilde{s_{j,i}}$.

\begin{figure}[!ht]
	\centering
	\includegraphics[scale=1, page=16]{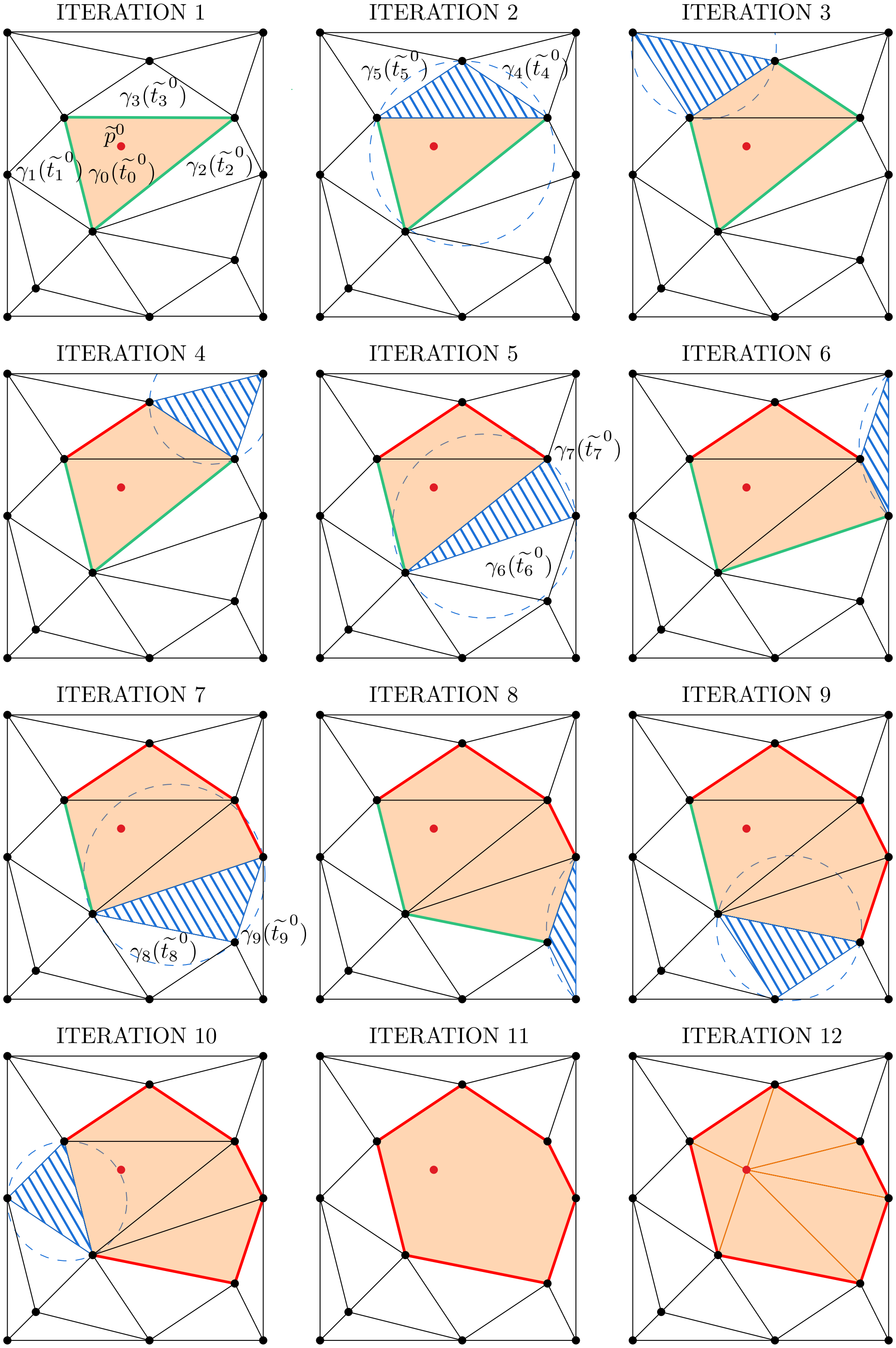}
	\caption{Insertion in the $4\varepsilon_0$-thick part.}
	\label{fig:algo in thick part}
\end{figure}

\begin{description}
\item[Iteration 0 :] Let $L_p$ be the list of boundary edges of the conflict
  zone of $\rep{p}$ with their isometries. Let $C_p$ be the list of the
  triangles of the conflict zone of $\rep{p}$ with their isometries. Let $Q$ be
  the queue that will contain pairs (triangle, edge) to be process during the
  DFS. In the Figure~\ref{fig:algo in thick part}, elements of $C_p, L_p$ and
  $Q$ are respectively displayed in orange, red and green.
  \\
  \textbf{Data :} $C_p = [ \: ], L_p = [ \: ]$ and $Q = [ \: ]$.

	\item[Iteration 1 :] Find a triangle $\rep{t_0}$ and an isometry $\gamma_0$ such that $\gamma_0(\rep{t_0})$ contains $\rep{p}$. Add $\rep{t_0}$ to $C_p$ and push $(\rep{t_1}, \gamma_0(\tilde{s_{0,1}})), (\rep{t_2}, \gamma_0(\tilde{s_{0,2}}))$ and $(\rep{t_3}, \gamma_0(\tilde{s_{0,3}}))$ to $Q$. \\
		\textbf{Data :} $C_p = [\: \rep{t_0} \: ], L_p = [ \: ]$ and $Q = [ \:  (\rep{t_3},\gamma_0(\tilde{s_{0,3}})) , (\rep{t_2}, \gamma_0(\tilde{s_{0,2}})), (\rep{t_1}, \gamma_0(\tilde{s_{0,1}}))  \: ]$.

	\item[Iteration 2 :] Pop the element
          $(\rep{t_3},\gamma_0(\tilde{s_{0,3}}))$ of $Q$ and denote by
          $\gamma_3$ the isometry that glues $\rep{t_3}$ with
          $\gamma_0(\rep{t_0})$ along $\gamma_0(\tilde{s_{0,3}})$. The
          circumdisk of $\gamma_3(\rep{t_3})$ contains $\rep{p}$, then  add
          $\rep{t_3}$ in $C_p$ and push $(\rep{t_4}, \gamma_3(\tilde{s_{3,4}}))$
          and $(\rep{t_5}, \gamma_3(\tilde{s_{3,5}}))$ in $Q$. \\
		\textbf{Data :} $C_p = [\: \rep{t_0}, \rep{t_3} \:], L_p = [\:]$ and \\
		$Q = [\: (\rep{t_5}, \gamma_3(\tilde{s_{3,5}})), (\rep{t_4}, \gamma_3(\tilde{s_{3,4}})),  (\rep{t_2}, \gamma_0(\tilde{s_{0,2}})), (\rep{t_1}, \gamma_0(\tilde{s_{0,1}})) \:]$.

	\item[Iteration 3 :] Pop the element $(\rep{t_5},\gamma_3(\tilde{s_{3,5}}))$ of $Q$ and denote by $\gamma_5$ the isometry that glues $\rep{t_5}$ with $\gamma_3(\rep{t_3})$ along $\gamma_3(\tilde{s_{3,5}})$. The circumdisk of $\gamma_5(\rep{t_5})$ does not contains $\rep{p}$, then add $\gamma_3(\tilde{s_{3,5}})$ in $L_p$. \\
		\textbf{Data :} $C_p = [\: \rep{t_0}, \rep{t_3} \:], L_p = [\: \gamma_3(\tilde{s_{3,5}}) \:]$ and $Q = [\: (\rep{t_4}, \gamma_3(\tilde{s_{3,4}})),  (\rep{t_2}, \gamma_0(\tilde{s_{0,2}})), (\rep{t_1}, \gamma_0(\tilde{s_{0,1}})) \:]$.

	\item[Iteration 4 :] Pop the element $(\rep{t_4}, \gamma_3(\tilde{s_{3,4}}))$ of $Q$ and denote by $\gamma_4$ the isometry that glues $\rep{t_4}$ with $\gamma_3(\rep{t_3})$ along $\gamma_3(\tilde{s_{3,4}})$. The circumdisk of $\gamma_4(\rep{t_4})$ does not contains $\rep{p}$, then add $\gamma_4(\tilde{s_{3,4}})$ in $L_p$. \\
		\textbf{Data :} $C_p = [\: \rep{t_0}, \rep{t_3} \:], L_p = [\: \gamma_3(\tilde{s_{3,5}}), \gamma_3(\tilde{s_{3,4}}) \:]$ and $Q = [\: (\rep{t_2}, \gamma_0(\tilde{s_{0,2}})), (\rep{t_1}, \gamma_0(\tilde{s_{0,1}})) \:]$.

	\item[Iteration 5 :]  Pop the element $(\rep{t_2},\gamma_0(\tilde{s_{0,2}}))$ of $Q$ and denote by $\gamma_2$ the isometry that glues $\rep{t_2}$ with $\gamma_0(\rep{t_0})$ along $\gamma_0(\tilde{s_{0,2}})$. The circumdisk of $\gamma_2(\rep{t_2})$ contains $\rep{p}$, then  add $\rep{t_2}$ in $C_p$ and push $(\rep{t_6}, \gamma_2(\tilde{s_{2,6}}))$ and $(\rep{t_7}, \gamma_2(\tilde{s_{2,7}}))$ in $Q$. \\
		\textbf{Data :} $C_p = [\: \rep{t_0}, \rep{t_3}, \rep{t_2} \:], L_p = [\: \gamma_3(\tilde{s_{3,5}}), \gamma_3(\tilde{s_{3,4}}) \:]$ and \\
		$Q = [\: (\rep{t_7}, \gamma_2(\tilde{s_{2,7}})), (\rep{t_6}, \gamma_2(\tilde{s_{2,6}})), (\rep{t_1}, \gamma_0(\tilde{s_{0,1}})) \:]$.

	\item[Iteration 6 :]Pop the element $(\rep{t_7}, \gamma_2(\tilde{s_{2,7}}))$ of $Q$ and denote by $\gamma_7$ the isometry that glues $\rep{t_7}$ with $\gamma_2(\rep{t_2})$ along $\gamma_2(\tilde{s_{2,7}})$. The circumdisk of $\gamma_7(\rep{t_7})$ does not contains $\rep{p}$, then add $\gamma_2(\tilde{s_{2,7}})$ in $L_p$. \\
		\textbf{Data :} $C_p = [\: \rep{t_0}, \rep{t_3}, \rep{t_2} \:], L_p = [\: \gamma_3(\tilde{s_{3,5}}), \gamma_3(\tilde{s_{3,4}}), \gamma_2(\tilde{s_{2,7}}) \:]$ and \\
		$Q = [\: (\rep{t_6}, \gamma_2(\tilde{s_{2,6}})), (\rep{t_1}, \gamma_0(\tilde{s_{0,1}})) \:]$.

	\item[Iteration 7 :] Pop the element $(\rep{t_6},\gamma_2(\tilde{s_{2,6}}))$ of $Q$ and denote by $\gamma_6$ the isometry that glues $\rep{t_6}$ with $\gamma_2(\rep{t_2})$ along $\gamma_2(\tilde{s_{2,6}})$. The circumdisk of $\gamma_6(\rep{t_6})$ contains $\rep{p}$, then  add $\rep{t_6}$ in $C_p$ and push $(\rep{t_8}, \gamma_6(\tilde{s_{6,8}}))$ and $(\rep{t_9}, \gamma_6(\tilde{s_{6,9}}))$ in $Q$. \\
		\textbf{Data :} $C_p = [\: \rep{t_0}, \rep{t_3}, \rep{t_2}, \rep{t_6} \:], L_p = [\: \gamma_3(\tilde{s_{3,5}}), \gamma_3(\tilde{s_{3,4}}), \gamma_2(\tilde{s_{2,7}}) \:]$ and \\
		$Q = [\: (\rep{t_9}, \gamma_6(\tilde{s_{6,9}})), (\rep{t_8}, \gamma_6(\tilde{s_{6,8}})), (\rep{t_1}, \gamma_0(\tilde{s_{0,1}})) \:]$.

	\item[Iteration 8 :] Pop the element $(\rep{t_9}, \gamma_6(\tilde{s_{6,9}}))$ of $Q$ and denote by $\gamma_9$ the isometry that glues $\rep{t_9}$ with $\gamma_6(\rep{t_6})$ along $\gamma_6(\tilde{s_{6,9}})$. The circumdisk of $\gamma_9(\rep{t_9})$ does not contains $\rep{p}$, then add $\gamma_6(\tilde{s_{6,9}})$ in $L_p$. \\
		\textbf{Data :} $C_p = [\: \rep{t_0}, \rep{t_3}, \rep{t_2}, \rep{t_6} \:], L_p = [\: \gamma_3(\tilde{s_{3,5}}), \gamma_3(\tilde{s_{3,4}}), \gamma_2(\tilde{s_{2,7}}), \gamma_6(\tilde{s_{6,9}}) \:]$ and \\
		$Q = [\: (\rep{t_8}, \gamma_6(\tilde{s_{6,8}})), (\rep{t_1}, \gamma_0(\tilde{s_{0,1}})) \:]$.

	\item[Iteration 9 :] Pop the element $(\rep{t_8}, \gamma_6(\tilde{s_{6,8}}))$ of $Q$ and denote by $\gamma_8$ the isometry that glues $\rep{t_8}$ with $\gamma_6(\rep{t_6})$ along $\gamma_6(\tilde{s_{6,8}})$. The circumdisk of $\gamma_8(\rep{t_8})$ does not contains $\rep{p}$, then add $\gamma_6(\tilde{s_{6,8}})$ in $L_p$. \\
		\textbf{Data :} $C_p = [\: \rep{t_0}, \rep{t_3}, \rep{t_2}, \rep{t_6} \:], L_p = [\: \gamma_3(\tilde{s_{3,5}}), \gamma_3(\tilde{s_{3,4}}), \gamma_2(\tilde{s_{2,7}}), \gamma_6(\tilde{s_{6,9}}), \gamma_6(\tilde{s_{6,8}}) \:]$ and \\
		$Q = [\: (\rep{t_1}, \gamma_0(\tilde{s_{0,1}})) \:]$.

	\item[Iteration 10 :] Pop the element $(\rep{t_1}, \gamma_0(\tilde{s_{0,1}}))$ of $Q$ and denote by $\gamma_1$ the isometry that glues $\rep{t_1}$ with $\gamma_0(\rep{t_0})$ along $\gamma_0(\tilde{s_{0,1}})$. The circumdisk of $\gamma_1(\rep{t_1})$ does not contains $\rep{p}$, then add $\gamma_0(\tilde{s_{0,1}})$ in $L_p$. \\
		\textbf{Data :} $C_p = [\: \rep{t_0}, \rep{t_3}, \rep{t_2}, \rep{t_6} \:], L_p = [\: \gamma_3(\tilde{s_{3,5}}), \gamma_3(\tilde{s_{3,4}}), \gamma_2(\tilde{s_{2,7}}), \gamma_6(\tilde{s_{6,9}}), \gamma_6(\tilde{s_{6,8}}), \gamma_0(\tilde{s_{0,1}}) \:]$ and $Q = [\:]$.

	\item[Iteration 11 :] Remove the triangles in $C_p$ from the data structure.

	\item[Iteration 12 :] Add the triangles with edges in $L_p$ and vertex $\rep{p}$ to the data structure.
\end{description}

\subsection{Insertion in the Thin Part}

\begin{figure}[!ht]
	\centering
	\includegraphics[scale=1, page=17]{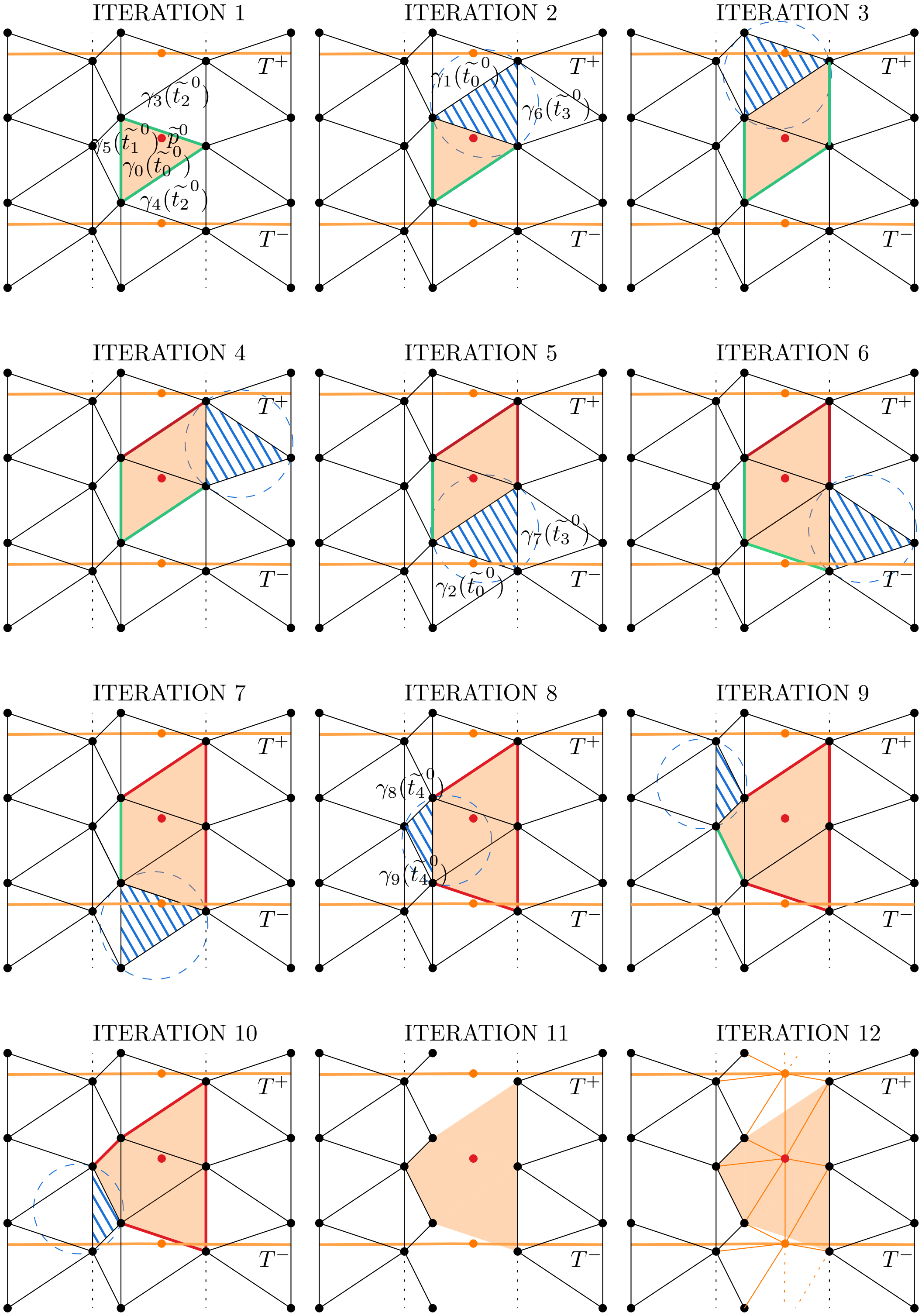}
	\caption{Insertion in the $4\varepsilon_0$-thin part.}
	\label{fig:algo in thin part}
\end{figure}

The following is a description of the insertion in the $4\varepsilon_0$-thin
part, it is illustrated in the Figure~\ref{fig:algo in thin part}. As above, we
use the notation $\tilde{s_{i,j}}$ for the common edge to the triangles
$\tilde{t_i}$ and $\tilde{t_j}$. As opposed to the $4\varepsilon_0$-thick part,
there may be $1$-cycle in the triangulation. Then, there may be a triangle
$\tilde{t_i}$ whose two adjacent triangles are copies of the same triangle
$\tilde{t_j}$. If it the case, we denote by $\tilde{s_{i,j}}$ and
$\tilde{\mathfrak{s}_{i,j}}$ the edges of $\tilde{t_i}$ in common with the two
copies of $\tilde{t_j}$.

\begin{description}
\item[Iteration 0 :] $C_p$ is the list of triangles in the restricted conflict
  zone of $\rep{p}$, and $L_p$ the list of its boundary edges.  Let $Q$ be the
  queue that will contain the pairs (triangle, edge) to be process during the
  DFS.  In the Figure~\ref{fig:algo in thick part}, elements of $C_p, L_p$ and
  $Q$ are respectively displayed in orange, red and green.
  \\
  \textbf{Data :} $C_p = [ \: ], L_p = [ \: ]$ and $Q = [ \: ]$.

	\item[Iteration 1 :] Find a triangle $\rep{t_0}$ and an isometry $\gamma_0$ such that $\gamma_0(\rep{t_0})$ contains $\rep{p}$. Add $\rep{t_0}$ to $C_p$ and push $(\rep{t_1}, \gamma_0(\tilde{s_{0,1}})), (\rep{t_2}, \gamma_0(\tilde{s_{0,2}}))$ and $(\rep{t_2}, \gamma_0(\tilde{\mathfrak{s}_{0,2}}))$ to $Q$. \\
		\textbf{Data :} $C_p = [\: \rep{t_0} \: ], L_p = [ \: ]$ and $Q = [ \:  (\rep{t_2},\gamma_0(\tilde{\mathfrak{s}_{0,2}})) , (\rep{t_2}, \gamma_0(\tilde{s_{0,2}})), (\rep{t_1}, \gamma_0(\tilde{s_{0,1}}))  \: ]$.

	\item[Iteration 2 :] Pop the element $(\rep{t_2},\gamma_0(\tilde{\mathfrak{s}_{0,2}}))$ of $Q$ and denote by $\gamma_3$ the isometry that glues $\rep{t_2}$ with $\gamma_0(\rep{t_0})$ along $\gamma_0(\tilde{\mathfrak{s}_{0,2}})$. The circumdisk of $\gamma_3(\rep{t_2})$ contains $\rep{p}$ and has its three vertices between $T^+$ and $T^-$, then  add $\rep{t_2}$ in $C_p$ and push $(\rep{t_3}, \gamma_3(\tilde{s_{2,3}}))$ and $(\rep{t_0}, \gamma_3(\tilde{s_{2,0}}))$ in $Q$. \\
		\textbf{Data :} $C_p = [\: \rep{t_2}, \rep{t_0} \: ], L_p = [ \: ]$ and \\
		$Q = [ \: (\rep{t_0}, \gamma_3(\tilde{s_{2,0}})) ,(\rep{t_3}, \gamma_3(\tilde{s_{2,3}})) , (\rep{t_2}, \gamma_0(\tilde{s_{0,2}})), (\rep{t_1}, \gamma_0(\tilde{s_{0,1}}))  \: ]$.

	\item[Iteration 3 :] Pop the element $(\rep{t_0}, \gamma_3(\tilde{s_{2,0}})) $ of $Q$ and denote by $\gamma_1$ the isometry that glues $\rep{t_0}$ with $\gamma_3(\rep{t_2})$ along $\gamma_3(\tilde{s_{2,0}})$. The circumdisk of $\gamma_1(\rep{t_0})$ does not contains $\rep{p}$ and the edge $\gamma_3(\tilde{s_{2,0}})$ has a vertex between $T^+$ and $T^-$, then add $\gamma_3(\tilde{s_{2,0}})$ in $L_p$. \\
		\textbf{Data :} $C_p = [\: \rep{t_2}, \rep{t_0} \: ], L_p = [ \: \gamma_3(\tilde{s_{2,0}}) \: ]$ and $Q = [ \: (\rep{t_3}, \gamma_3(\tilde{s_{2,3}})) , (\rep{t_2}, \gamma_0(\tilde{s_{0,2}})), (\rep{t_1}, \gamma_0(\tilde{s_{0,1}}))  \: ]$.

	\item[Iteration 4 :] Pop the element $(\rep{t_3}, \gamma_3(\tilde{s_{2,3}}))$ of $Q$ and denote by $\gamma_6$ the isometry that glues $\rep{t_3}$ with $\gamma_3(\rep{t_2})$ along $\gamma_3(\tilde{s_{2,3}})$. The circumdisk of $\gamma_6(\rep{t_3})$ does not contains $\rep{p}$ and the edge $\gamma_3(\tilde{s_{2,3}})$ has a vertex between $T^+$ and $T^-$, then add $\gamma_3(\tilde{s_{2,3}})$ in $L_p$. \\
		\textbf{Data :} $C_p = [\: \rep{t_2}, \rep{t_0} \: ], L_p = [ \: \gamma_3(\tilde{s_{2,3}}), \gamma_3(\tilde{s_{2,0}}) \: ]$ and $Q = [ \: (\rep{t_2}, \gamma_0(\tilde{s_{0,2}})), (\rep{t_1}, \gamma_0(\tilde{s_{0,1}}))  \: ]$.

	\item[Iteration 5 :] Pop the element $(\rep{t_2},
          \gamma_0(\tilde{s_{0,2}}))$ of $Q$ and denote by $\gamma_4$ the
          isometry that glues $\rep{t_2}$ with $\gamma_0(\rep{t_0})$ along
          $\gamma_0(\tilde{s_{0,2}})$. The circumdisk of $\gamma_4(\rep{t_2})$
          contains $\rep{p}$ and this triangle has two vertices between $T^+$ and $T^-$, then add $\rep{t_2}$ in $C_p$ and push $(\rep{t_0}, \gamma_4(\tilde{\mathfrak{s}_{2,0}}))$ and $(\rep{t_3}, \gamma_4(\tilde{s_{2,3}}))$ in $Q$. \\
		\textbf{Data :} $C_p = [\: \rep{t_2}, \rep{t_2}, \rep{t_0} \: ], L_p = [ \: \gamma_3(\tilde{s_{2,3}}), \gamma_3(\tilde{s_{2,0}}) \: ]$ and \\
		$Q = [ \: (\rep{t_3}, \gamma_4(\tilde{s_{2,3}})) ,(\rep{t_0}, \gamma_4(\tilde{\mathfrak{s}_{2,0}})), (\rep{t_1}, \gamma_0(\tilde{s_{0,1}}))  \: ]$.

	\item[Iteration 6 :] Pop the element $(\rep{t_3}, \gamma_4(\tilde{s_{2,3}}))$ of $Q$ and denote by $\gamma_7$ the isometry that glues $\rep{t_3}$ with $\gamma_4(\rep{t_2})$ along $\gamma_4(\tilde{s_{2,3}})$. The circumdisk of $\gamma_7(\rep{t_3})$ does not contain $\rep{p}$ and the edge $\gamma_4(\tilde{s_{2,3}})$ has a vertex between $T^+$ and $T^-$, then add $\gamma_4(\tilde{s_{2,3}})$ in $L_p$.\\
		\textbf{Data :} $C_p = [\: \rep{t_2}, \rep{t_2}, \rep{t_0} \: ], L_p = [ \: \gamma_4(\tilde{s_{2,3}}), \gamma_3(\tilde{s_{2,3}}), \gamma_3(\tilde{s_{2,0}}) \: ]$ and \\ $Q = [ \: (\rep{t_0}, \gamma_4(\tilde{\mathfrak{s}_{2,0}})), (\rep{t_1}, \gamma_0(\tilde{s_{0,1}}))  \: ]$.

	\item[Iteration 7 :] Pop the element $(\rep{t_0}, \gamma_4(\tilde{\mathfrak{s}_{2,0}}))$ of $Q$ and denote by $\gamma_2$ the isometry that glues $\rep{t_0}$ with $\gamma_4(\rep{t_2})$ along $\gamma_4(\tilde{\mathfrak{s}_{2,0}})$. The circumdisk of $\gamma_2(\rep{t_0})$ does not contain $\rep{p}$, then add $\gamma_4(\tilde{\mathfrak{s}_{2,0}})$ in $L_p$.\\
		\textbf{Data :} $C_p = [\: \rep{t_2}, \rep{t_2}, \rep{t_0} \: ], L_p = [ \: \gamma_4(\tilde{\mathfrak{s}_{2,0}}), \gamma_4(\tilde{s_{2,3}}), \gamma_3(\tilde{s_{2,3}}), \gamma_3(\tilde{s_{2,0}}) \: ]$ and $Q = [ \: (\rep{t_1}, \gamma_0(\tilde{s_{0,1}}))  \: ]$.

	\item[Iteration 8 :] Pop the element $(\rep{t_1}, \gamma_0(\tilde{s_{0,1}}))$ of $Q$ and denote by $\gamma_5$ the isometry that glues $\rep{t_1}$ with $\gamma_0(\rep{t_0})$ along $\gamma_0(\tilde{s_{0,1}})$. The circumdisk of $\gamma_5(\rep{t_1})$ contains $\rep{p}$ and has its three vertices between $T^+$ and $T^-$, then  add $\rep{t_1}$ in $C_p$ and push $(\rep{t_4}, \gamma_5(\tilde{s_{1,4}}))$ and $(\rep{t_4}, \gamma_5(\tilde{\mathfrak{s}_{1,4}}))$ in $Q$. \\
		\textbf{Data :} $C_p = [\: \rep{t_1}, \rep{t_2}, \rep{t_2}, \rep{t_0} \: ], L_p = [ \: \gamma_4(\tilde{\mathfrak{s}_{2,0}}), \gamma_4(\tilde{s_{2,3}}), \gamma_3(\tilde{s_{2,3}}), \gamma_3(\tilde{s_{2,0}}) \: ]$ and \\
		$Q = [ \: (\rep{t_4}, \gamma_5(\tilde{\mathfrak{s}_{1,4}})), (\rep{t_4}, \gamma_5(\tilde{s_{1,4}})) \: ]$.

	\item[Iteration 9 :] Pop the element $(\rep{t_4}, \gamma_5(\tilde{\mathfrak{s}_{1,4}}))$ of $Q$ and denote by $\gamma_8$ the isometry that glues $\rep{t_4}$ with $\gamma_5(\rep{t_1})$ along $\gamma_5(\tilde{\mathfrak{s}_{1,4}}))$. The circumdisk of $\gamma_8(\rep{t_4})$ does not contain $\rep{p}$ and the edge $\gamma_5(\tilde{\mathfrak{s}_{1,4}})$ has a vertex between $T^+$ and $T^-$, then add $\gamma_5(\tilde{\mathfrak{s}_{1,4}})$ in $L_p$.\\
		\textbf{Data :} $C_p = [\: \rep{t_1}, \rep{t_2}, \rep{t_2}, \rep{t_0} \: ], L_p = [ \: \gamma_5(\tilde{\mathfrak{s}_{1,4}}), \gamma_4(\tilde{\mathfrak{s}_{2,0}}), \gamma_4(\tilde{s_{2,3}}), \gamma_3(\tilde{s_{2,3}}), \gamma_3(\tilde{s_{2,0}}) \: ]$ and \\
		$Q = [ \: (\rep{t_4}, \gamma_5(\tilde{s_{1,4}})) \: ]$.

	\item[Iteration 10 :] Pop the element $ (\rep{t_4}, \gamma_5(\tilde{s_{1,4}}))$ of $Q$ and denote by $\gamma_9$ the isometry that glues $\rep{t_4}$ with $\gamma_5(\rep{t_1})$ along $\gamma_5(\tilde{s_{1,4}}))$. The circumdisk of $\gamma_9(\rep{t_4})$ does not contain $\rep{p}$ and the edge $\gamma_5(\tilde{s_{1,4}})$ has a vertex between $T^+$ and $T^-$, then add $\gamma_5(\tilde{s_{1,4}})$ in $L_p$.\\
		\textbf{Data :} $C_p = [\: \rep{t_1}, \rep{t_2}, \rep{t_2}, \rep{t_0} \: ], L_p = [ \: \gamma_5(\tilde{s_{1,4}}), \gamma_5(\tilde{\mathfrak{s}_{1,4}}), \gamma_4(\tilde{\mathfrak{s}_{2,0}}), \gamma_4(\tilde{s_{2,3}}), \gamma_3(\tilde{s_{2,3}}), \gamma_3(\tilde{s_{2,0}}) \: ]$ and
		$Q = [ \: ]$.

	\item[Iteration 11 :] Remove the triangles in $C_p$ from the data structure.
	\item[Iteration 12 :] Add the triangles with edges in $L_p$ and vertex $\rep{p}$ to the data structure, handling possible conflicts involving $T(\rep{p})$ and $T^{-1}(\rep{p})$.
\end{description}

%%%%%%%%%%%%%%%%%%%%%%%%%%%%%%%%%%%%%%%%%%%%%%%%%%%%%%%%%%%%%%%%%%%%%%%%%%%%%%%%%%%%
%%%%%%%%%%%%%%%%%%%%%%%%%%%%% Section  %%%%%%%%%%%%%%%%%%%%%%%%%%%%%%%%%%%%%%%%%%%%%
%%%%%%%%%%%%%%%%%%%%%%%%%%%%%%%%%%%%%%%%%%%%%%%%%%%%%%%%%%%%%%%%%%%%%%%%%%%%%%%%%%%%
\section{Tool Use}\label{sec:Tool Use}

All figures were manually created using the Ipe drawing editor, together with its hyperbolic geometry Ipelets. AI-based tools were used for language-related assistance, including proofreading, grammar correction, and improvements to the fluency and clarity of the English prose (and, hopefully, to help us overcome our French accents). No AI tools were used to generate figures or mathematical results.

%%%%%%%%%%%%%%%%%%%%%%%%%%%%%%%%%%%%%%%%%%%%%%%%%%%%%%%%%%%%%%%%%%%%%%%%%%%%%%%%%%%%
%%%%%%%%%%%%%%%%%%%%%%%%% Bibliographie %%%%%%%%%%%%%%%%%%%%%%%%%%%%%%%%%%%%%%%%%%%%
%%%%%%%%%%%%%%%%%%%%%%%%%%%%%%%%%%%%%%%%%%%%%%%%%%%%%%%%%%%%%%%%%%%%%%%%%%%%%%%%%%%%
\clearpage
\bibliography{Mabiblio}

\begin{thebibliography}{10}

\bibitem{beardon_geometry_1983}
Alan~F. Beardon.
\newblock {\em The {Geometry} of {Discrete} {Groups}}, volume~91 of {\em
  Graduate {Texts} in {Mathematics}}.
\newblock Springer, New York, NY, 1983.
\newblock \href {https://doi.org/10.1007/978-1-4612-1146-4}
  {\path{doi:10.1007/978-1-4612-1146-4}}.

\bibitem{bdt-2013}
Mikhail Bogdanov, Olivier Devillers, and Monique Teillaud.
\newblock Hyperbolic delaunay complexes and voronoi diagrams made practical.
\newblock In {\em Proceedings of the twenty-ninth Annual Symposium on
  Computational Geometry}, pages 67--76, 2013.

\bibitem{bogdanov_delaunay}
Mikhail Bogdanov and Monique Teillaud.
\newblock {Delaunay triangulations and cycles on closed hyperbolic surfaces}.
\newblock Research Report RR-8434, {INRIA}, December 2013.
\newblock URL: \url{https://inria.hal.science/hal-00921157}.

\bibitem{boissonnat1998algorithmic}
J.D. Boissonnat and M.~Yvinec.
\newblock {\em Algorithmic Geometry}.
\newblock Cambridge University Press, 1998.

\bibitem{Bowyer_1981}
A.~Bowyer.
\newblock Computing dirichlet tessellations.
\newblock {\em The Computer Journal}, 24(2):162--166, 01 1981.
\newblock \href {https://doi.org/10.1093/comjnl/24.2.162}
  {\path{doi:10.1093/comjnl/24.2.162}}.

\bibitem{buser_geometry_2010}
Peter Buser.
\newblock {\em Geometry and {Spectra} of {Compact} {Riemann} {Surfaces}}.
\newblock Springer, Boston, 1992.
\newblock \href {https://doi.org/10.1007/978-0-8176-4992-0}
  {\path{doi:10.1007/978-0-8176-4992-0}}.

\bibitem{cgal:ct-pt3-25b}
Manuel Caroli, Aymeric Pell{\'e}, Mael Rouxel-Labb{\'e}, and Monique Teillaud.
\newblock {3D} periodic triangulations.
\newblock In {\em {CGAL} User and Reference Manual}. {CGAL Editorial Board},
  {6.1} edition, 2025.
\newblock URL:
  \url{https://doc.cgal.org/6.1/Manual/packages.html#PkgPeriodic3Triangulation3}.

\bibitem{caroli:hal-02954152}
Manuel Caroli and Monique Teillaud.
\newblock {Computing 3D Periodic Triangulations}.
\newblock In {\em {Lecture Notes in Computer Science}}, volume 5757 of {\em
  Lecture Notes in Computer Science}, pages 59--70, Copenhagen, Denmark,
  September 2009. {Springer}.
\newblock URL: \url{https://inria.hal.science/hal-02954152}, \href
  {https://doi.org/10.1007/978-3-642-04128-0\_6}
  {\path{doi:10.1007/978-3-642-04128-0\_6}}.

\bibitem{clarkson_building_2006}
Kenneth~L. Clarkson.
\newblock Building triangulations using epsilon-nets.
\newblock In {\em STOC '06}, page 326–335, New York, NY, USA, 2006.
\newblock URL: \url{https://kenclarkson.org/enet_tris/p.pdf}, \href
  {https://doi.org/10.1145/1132516.1132564}
  {\path{doi:10.1145/1132516.1132564}}.

\bibitem{Despre_Kolbe_Parlier_Teillaud_2025}
Vincent Despre, Benedikt Kolbe, Hugo Parlier, and Monique Teillaud.
\newblock Computing a dirichlet domain for a hyperbolic surface.
\newblock {\em Journal of Computational Geometry}, 15(2):40–56, Feb. 2025.
\newblock URL: \url{https://jocg.org/index.php/jocg/article/view/5169}, \href
  {https://doi.org/10.20382/jocg.v15i2a2} {\path{doi:10.20382/jocg.v15i2a2}}.

\bibitem{esa2025}
Vincent Despr{\'e}, Camille Lanuel, Marc Pouget, and Monique Teillaud.
\newblock e-net algorithm implementation on hyperbolic surfaces.
\newblock In {\em Proceedings 33th European Symposium on Algorithms}, 2025.

\bibitem{despre_computing_2024}
Vincent Despré, Camille Lanuel, and Monique Teillaud.
\newblock Computing an epsilon-net of a closed hyperbolic surface.
\newblock In {\em EuroCG'24 - 40th European Workshop on Computational
  Geometry}, March 2024.
\newblock URL: \url{https://hal.science/hal-04509616}.

\bibitem{despre_flipping_2020}
Vincent Despré, Jean-Marc Schlenker, and Monique Teillaud.
\newblock Flipping geometric triangulations on hyperbolic surfaces.
\newblock {\em LIPIcs, Volume 164, SoCG 2020}, 164:35:1--35:16, 2020.
\newblock \href {https://doi.org/10.4230/LIPICS.SOCG.2020.35}
  {\path{doi:10.4230/LIPICS.SOCG.2020.35}}.

\bibitem{ebbens:hal-03664678}
Matthijs Ebbens, Iordan Iordanov, Monique Teillaud, and Gert Vegter.
\newblock {Delaunay triangulations of generalized Bolza surfaces}.
\newblock {\em {Journal of Computational Geometry}}, 13(1):125--177, April
  2022.
\newblock URL: \url{https://inria.hal.science/hal-03664678}, \href
  {https://doi.org/10.20382/jocg.v13i1a5} {\path{doi:10.20382/jocg.v13i1a5}}.

\bibitem{parlier_minimal_2023}
Matthijs Ebbens, Hugo Parlier, and Gert Vegter.
\newblock Minimal {Delaunay} {Triangulations} of {Hyperbolic} {Surfaces}.
\newblock {\em Discrete \& Computational Geometry}, 69(2):568--592, 2023.
\newblock URL: \url{https://link.springer.com/10.1007/s00454-022-00373-0},
  \href {https://doi.org/10.1007/s00454-022-00373-0}
  {\path{doi:10.1007/s00454-022-00373-0}}.

\bibitem{epp-2003}
David Eppstein.
\newblock Hyperbolic geometry, {M}{\"o}bius transformations, and geometric
  optimization.
\newblock In {\em MSRI Introductory Workshop on Discrete and Computational
  Geometry}, 2003.

\bibitem{iordanov_implementing_2017}
Iordan Iordanov and Monique Teillaud.
\newblock Implementing {Delaunay} {Triangulations} of the {Bolza} {Surface}.
\newblock {\em LIPIcs, Volume 77, SoCG 2017}, 77:44:1--44:15, 2017.
\newblock \href {https://doi.org/10.4230/LIPICS.SOCG.2017.44}
  {\path{doi:10.4230/LIPICS.SOCG.2017.44}}.

\bibitem{cgal:k-pt2-13-25b}
Nico Kruithof.
\newblock {2D} periodic triangulations.
\newblock In {\em {CGAL} User and Reference Manual}. {CGAL Editorial Board},
  {6.1} edition, 2025.
\newblock URL:
  \url{https://doc.cgal.org/6.1/Manual/packages.html#PkgPeriodic2Triangulation2}.

\bibitem{2025LanuelPhD}
Camille Lanuel.
\newblock {\em {Computing an $\varepsilon$-net of a hyperbolic surface}}.
\newblock Theses, {Universit{\'e} de Lorraine}, November 2025.
\newblock URL: \url{https://hal.science/tel-05385908}.

\bibitem{cgal:rtw-tos2-25b}
Mael Rouxel-Labb{\'e}, Monique Teillaud, and Claudia Werner.
\newblock {2D} triangulations on the sphere.
\newblock In {\em {CGAL} User and Reference Manual}. {CGAL Editorial Board},
  {6.1} edition, 2025.
\newblock URL:
  \url{https://doc.cgal.org/6.1/Manual/packages.html#PkgTriangulationOnSphere2}.

\bibitem{stt-1986}
Daniel~Dominic Sleator, Robert~Endre Tarjan, and William~P Thurston.
\newblock Rotation distance, triangulations, and hyperbolic geometry.
\newblock In {\em Proceedings of the eighteenth annual ACM symposium on Theory
  of computing}, pages 122--135, 1986.

\bibitem{watson81}
D.~F. Watson.
\newblock {Computing the n-dimensional Delaunay tessellation with application
  to Voronoi polytopes}.
\newblock {\em The Computer Journal}, 24(2):167--172, 01 1981.
\newblock \href {https://doi.org/10.1093/comjnl/24.2.167}
  {\path{doi:10.1093/comjnl/24.2.167}}.

\end{thebibliography}

\newpage
\appendix

\section{Proof of Lemma~\ref{lem:dist w-d}}\label{sec:proof distance w-d}
\label{sec:proof lemma distance w-d}
To prove Lemma~\ref{lem:dist w-d}, we start with several technical results

\begin{lemma}\label{lem:1/ch-th/sh=1-th/th}
	We have the equality in $\R$:
	\[ \forall (a,b) \in \R \times \R^*, \quad \frac{1}{\cosh(a)^2} - \left( \frac{\tanh(a)}{\sinh(b)}\right)^2 = 1 - \left( \frac{\tanh(a)}{\tanh(b)} \right)^2. \]
\end{lemma}

\begin{proof}
	The equality $\cosh^2 - \sinh^2 = 1$ is used twice. Let $(a,b) \in \R \times \R^*$, then
	\begin{align*}
		\frac{1}{\cosh(a)^2} - \left( \frac{\tanh(a)}{\sinh(b)}\right)^2
		&= \frac{\cosh(a)^2 - \sinh(a)^2}{\cosh(a)^2} - \left( \frac{\tanh(a)}{\sinh(b)}\right)^2 \\
		&= 1 - \tanh(a)^2 \left( 1 + \frac{1}{\sinh(b)^2} \right) \\
		&= 1 - \tanh(a)^2 \left(1 + \frac{\cosh(b)^2 -\sinh(b)^2 }{\sinh(b)^2} \right) \\
		&= 1 - \left( \frac{\tanh(a)}{\tanh(b)} \right)^2.
	\end{align*}
\end{proof}
%&= 1 - \tanh(a)^2 \left( \frac{\cosh(b)^2}{\sinh(b)^2} \right) \\ %(avant dernière ligne)

\begin{lemma}\label{lem:calcul d((b,T(b)),Delta)}
	Let $\tilde{b_i}$ be a point lying on the boundary of a $4\varepsilon_0$-banana of axis $\Delta$. Let $T$ be the translation associated to the banana, we have
	\[ d_h([\tilde{b_i}, T(\tilde{b_i})], \Delta) = \arccosh \left( \frac{\tanh(2 \varepsilon_0)}{\tanh(\systole / 2)} \right). \]
\end{lemma}

\begin{figure}[!ht]
  \centering
  \includegraphics[scale=1, page=15]{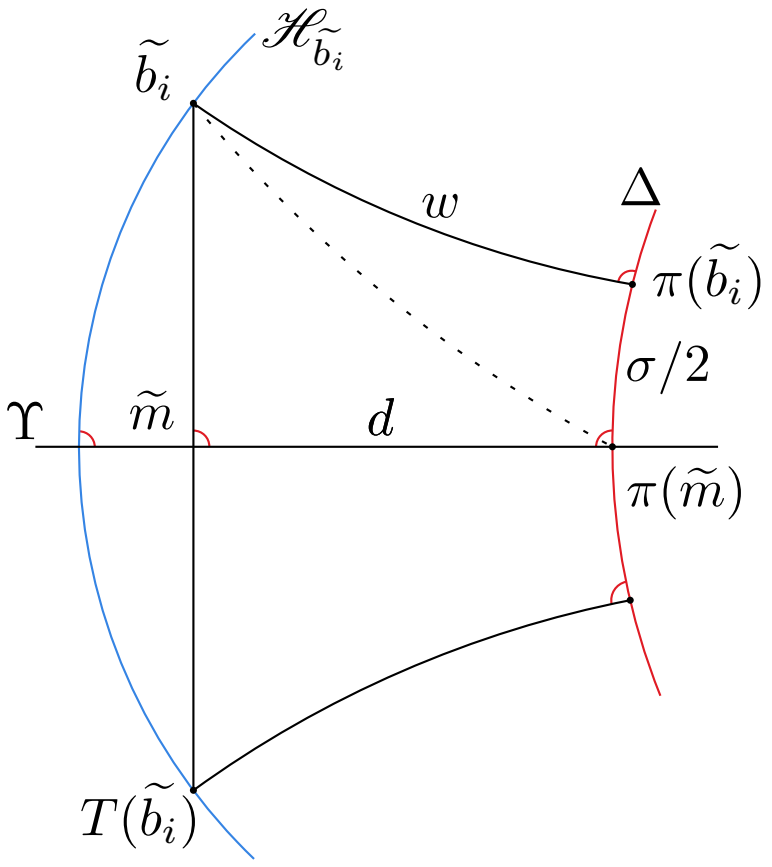}
  \caption{Illustration of the proof of Lemma~\ref{lem:calcul d((b,T(b)),Delta)}.}
  \label{fig:proof calc d}
\end{figure}

\begin{proof}
  Define $d:= d_h([\tilde{b_i}, T(\tilde{b_i})], \Delta)$, let $\tilde{m}$ be
  the midpoint of the geodesic segment $[\tilde{b_i}, T(\tilde{b_i})]$ and $w$
  be the radius of $\mathcal{H}_{\tilde{b_i}}$ the hypercycle of axis $\Delta$ passing through $\tilde{b_i}$ and $T(\tilde{b_i})$. \\
  First, we show that the geodesic line orthogonal to both $\Delta$ and the line
  $(\tilde{b_i}, T(\tilde{b_i}))$ goes through $\tilde{m}$, which proves that
  $d = d_h(\tilde{m}, \proj (\tilde{m}))$. Then we use trigonometric formulas to
  compute the distance $d$, see Figure~\ref{fig:proof calc d}.

	Let $\Upsilon$ be the  line orthogonal to both $\Delta$ and the line
        $(\tilde{b_i}, T(\tilde{b_i}))$. As $\Upsilon$ is orthogonal to
        $\Delta$, then $\Upsilon$ is also orthogonal to
        $\mathcal{H}_{\tilde{b_i}}$. In particular, $\Delta$,
        $\mathcal{H}_{\tilde{b_i}}$ and $(\tilde{b_i}, T(\tilde{b_i}))$ are
        invariant under reflection across the axis $\Upsilon$. Then, this
        reflection maps $\tilde{b_i}$ to $T(\tilde{b_i})$. We deduce that
        $\Upsilon \cap (\tilde{b_i}, T(\tilde{b_i}))$ is exactly the midpoint
        $\tilde{m}$ of the segment $[\tilde{b_i}, T(\tilde{b_i})]$.
	To compute $d$, we remark that triangles $\tilde{b_i}, \tilde{m}, \proj
        (\tilde{m})$ and $\tilde{b_i}, \proj (\tilde{b_i}), \proj (\tilde{m})$
        are right triangles in $\tilde{m}$ and $\proj (\tilde{b_i})$
        respectively. By the hyperbolic Pythagorean Theorem, we deduce that
	\[ \cosh(\systole /2) \cosh(w) = \cosh( 2 \varepsilon_0) \cosh(d). \]
	Moreover,  Theorem~\ref{thme:collar thme} yields
	\[ \cosh(w) = \frac{\sinh(2\varepsilon_0)}{\sinh(\systole/2)}. \]
	and it follows that
	\[ \frac{\tanh(2 \varepsilon_0)}{ \tanh( \systole / 2)} = \cosh(d).\]
\end{proof}

\begin{proof}[Proof of Lemma~\ref{lem:dist w-d}]
	By Theorem~\ref{thme:collar thme} and Lemma~\ref{lem:calcul d((b,T(b)),Delta)}, we know that
	\[ w = \arccosh \left( \frac{\sinh(2\varepsilon_0)}{\sinh(\systole / 2)} \right), \quad d = \arccosh \left( \frac{\tanh(2\varepsilon_0)}{\tanh( \systole / 2)} \right). \]
	Use the fact that $\arccosh(x) = \ln \left( x + \sqrt{x^2 - 1} \right) = \ln(x) + \ln \left( 1 + \sqrt{1 - \frac{1}{x^2}} \right)$ for $x > 1$, then
	\begin{multline*}
		w-d = \ln \left( \frac{\sinh(2 \varepsilon_0)}{\sinh( \systole / 2)} \right) + \ln \left( 1 + \sqrt{1 - \left( \frac{\sinh(\systole / 2)}{\sinh(2\varepsilon_0)} \right)^2} \right) - \ln \left( \frac{\tanh(2 \varepsilon_0)}{\tanh( \systole / 2)} \right) \\
		- \ln \left( 1 + \sqrt{1 - \left( \frac{\tanh(\systole / 2)}{\tanh(2\varepsilon_0)} \right)^2} \right).
	\end{multline*}
	However,
	\begin{equation*} - \ln \left( \frac{\tanh(2 \varepsilon_0)}{\tanh( \systole / 2)} \right) = - \ln \left( \frac{\sinh(2 \varepsilon_0)}{\sinh( \systole / 2)} \right) + \ln ( \cosh(2 \varepsilon_0)) - \ln( \cosh( \systole / 2)).
	\end{equation*}
	Then,
	\begin{align*}
		w-d &= \ln( \cosh(2\varepsilon_0)) + \ln \left( 1 + \sqrt{1 - \left( \frac{\sinh(\systole / 2)}{\sinh(2\varepsilon_0)} \right)^2} \right) - \ln( \cosh( \systole / 2)) \\
		&\hspace{7cm} - \ln \left( 1 + \sqrt{1 - \left( \frac{\tanh(\systole / 2)}{\tanh(2\varepsilon_0)} \right)^2} \right) \\
		&= \ln( \cosh(2\varepsilon_0)) + \ln \left( \frac{1}{\cosh( \systole / 2)} + \sqrt{ \frac{1}{\cosh( \systole / 2)^2} - \left( \frac{\tanh(\systole / 2)}{\sinh(2\varepsilon_0)} \right)^2} \right) \\
		&\hspace{7cm} - \ln \left( 1 + \sqrt{1 - \left( \frac{\tanh(\systole / 2)}{\tanh(2\varepsilon_0)} \right)^2} \right) \\
		&= \ln( \cosh(2\varepsilon_0)) + \ln \left( \frac{1}{\cosh( \systole / 2)} + \sqrt{1 - \left( \frac{\tanh(\systole / 2)}{\tanh(2\varepsilon_0)} \right)^2} \right) \\
		&\hspace{7cm} - \ln \left( 1 + \sqrt{1 - \left( \frac{\tanh(\systole / 2)}{\tanh(2\varepsilon_0)} \right)^2} \right),
	\end{align*}
	where we used Lemma~\ref{lem:1/ch-th/sh=1-th/th} to go from the second
        to the third line.\\
	Thus, we have $w-d \leq \ln(\cosh( 2 \varepsilon_0))< \varepsilon_0.$
\end{proof}

\section{Delaunay Triangulation of an Infinite Point Set}
\label{sec:DL triangulation in H}

We were not able to find a reference in the literature for the existence of the
Delaunay triangulation of an infinite point set. We give such a proof for the
case of a set of points without accumulation point. In particular, the lift of a
finite point set on a hyperbolic surface is an infinite point set without
accumulation point in $\H$.

Let $\tilde{E}$ be a set of points in $\H$ with no accumulation
point. The goal of this section is to prove the existence of $\DT(\tilde{E})$,
the Delaunay triangulation of $\tilde{E}$.
If $\tilde{E}$ is a finite set of points, as hyperbolic circles, horocycles and hypercycles
are euclidean circles or part of euclidean circles, the triangles of the
hyperbolic and the Euclidean Delaunay triangulations are the
same. Alternatively, as in \cite{bdt-2013}, one may discard triangles and edges
in the hyperbolic Delaunay triangulation that only have empty disks that are
bounded by hypercycles, this has the advantage that the Delaunay triangulation is
then the dual of the hyperbolic Voronoi diagram. In that case, the hyperbolic
Delaunay is only a subset of the Euclidean Delaunay but this does not change our
existence proof.

In the Euclidean case, calculating the Delaunay triangulation of a finite point set
is equivalent to calculating the lower convex hull of this set lifted on a
paraboloid~\cite{boissonnat1998algorithmic}. This justifies the existence of
the Euclidean and thus the hyperbolic Delaunay triangulation.
If $\tilde{E}$ is an infinite point set, we construct the triangulation by
considering triangulations in a sequence of nested compact subsets.
We first show a technical lemma.

\begin{lemma}\label{lem:2pts edge vide}
	Let $\tilde{e}$ be a segment such that every circumdisk of $\tilde{e}$ contains a point of $\tilde{E}$. Then there exists two points $\tilde{l}, \tilde{r} \in \tilde{E}$ such that every circumdisk of $\tilde{e}$ contains either $\tilde{l}$ or $\tilde{r}$.
\end{lemma}

\begin{figure}[!ht]
	\centering
	\includegraphics[scale=1, page=26]{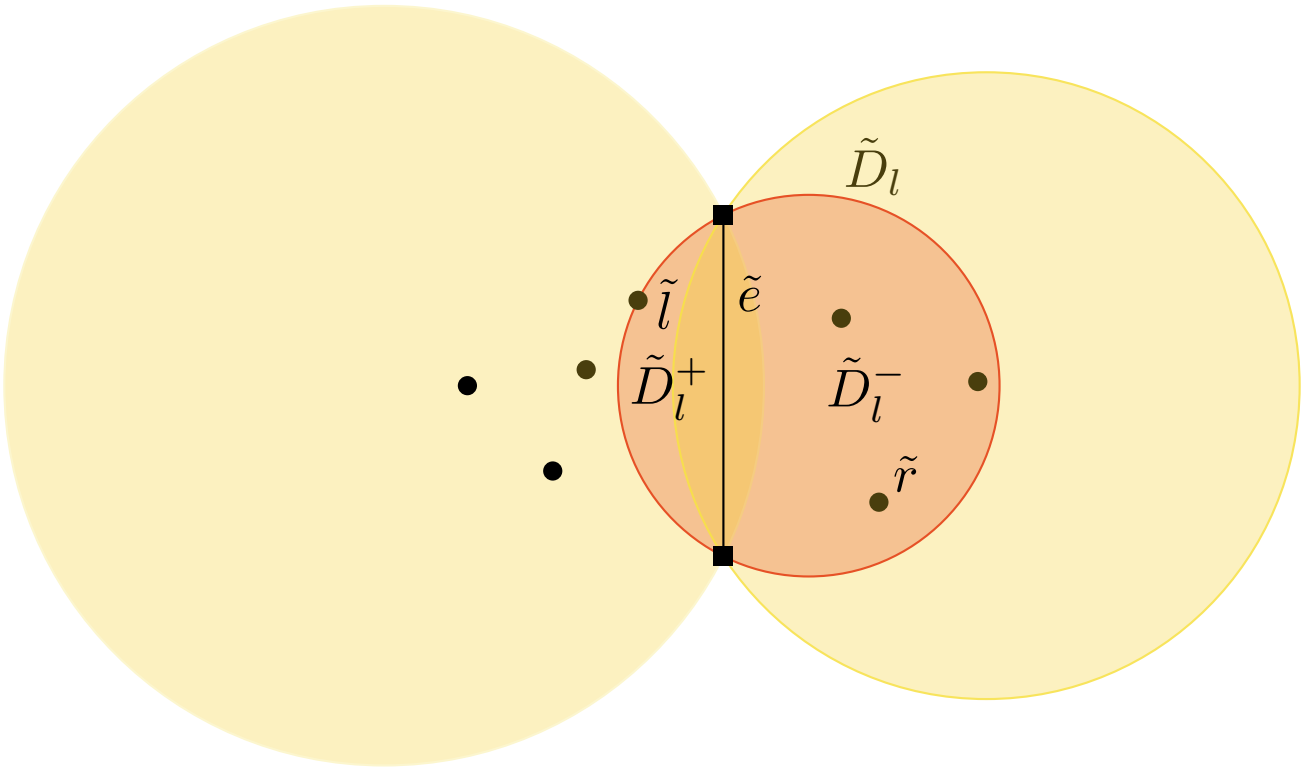}
	\caption{Illustration for the proof of Lemma~\ref{lem:2pts edge vide}. The black points represent some points of $\tilde{E}$.}
	\label{fig:proof lem 2pts}
\end{figure}

\begin{proof}
Consider the pencil of disks having $\tilde{e}$ as a chord. Then $\tilde{e}$ divides each disk $\tilde{D}$ in the pencil into two regions, labeled $\tilde{D}^+$ and $\tilde{D}^-$, where the regions with the same sign exponent lie on the same side of $\tilde{e}$. Since there is no accumulation point, there exists a point $\tilde{l}$ of $\tilde{E}$ such that the circumscribed disk $\tilde{D}_l$ of $\tilde{l}$ and $\tilde{e}$ has its region $\tilde{D}_l^+$ empty (see Figure~\ref{fig:proof lem 2pts}). By assumption, $\tilde{D}_l$ is nonempty and therefore contains a point $\tilde{r}$ of $\tilde{E}$ lying in $\tilde{D}_l^-$. However, any disk in the pencil contains either $\tilde{D}_l^+$ or $\tilde{D}_l^-$, and therefore contains $\tilde{l}$ or $\tilde{r}$.
\end{proof}

We now construct the Delaunay triangulation of $\tilde{E}$ and first assume that the points in $\tilde{E}$ are in general position, that is, no three points are collinear and no four points are concyclic.

Let $(K_n)_{n \in \N}$ be a sequence of nested compact subsets such that
$\bigcup_{n \in \N} K_n = \H$, and for each $n$, let $\DT_n(\tilde{E})$ be the Delaunay triangulation of the points of $\tilde{E}$ included in $K_n$. As
$\tilde{E}$ has no accumulation point, there are a finite number of points of
$\tilde{E}$ in $K_n$, therefore the triangulation $\DT_n(\tilde{E})$ is
well-defined for any $n$. Let us show that the triangulation
$\DT(\tilde{E}) := \lim_{n \rightarrow +\infty} \DT_n(\tilde{E})$ is well-defined and is a Delaunay triangulation.

Recall that an edge $\tilde{e}$ is in a Delaunay triangulation if and only if there exists an empty circumdisk to $\tilde{e}$.
Let $N \in \N$ and $\tilde{p_1}, \tilde{p_2} \in \tilde{E} \cap K_N$, if there exists a circumdisk to $[\tilde{p_1}, \tilde{p_2}]$ containing no points of $\tilde{E}$, then the edge $[\tilde{p_1}, \tilde{p_2}]$ is in $\DT_n(\tilde{E})$ for all $n \geq N$. Otherwise, by Lemma~\ref{lem:2pts edge vide}, there exist two points $\tilde{l}, \tilde{r}$ of $\tilde{E}$ such that each circumdisk to $[\tilde{p_1}, \tilde{p_2}]$ contains $\tilde{l}$ or $\tilde{r}$. As $\bigcup_{n \in \N} K_n = \H$, there exists an integer $M$ such that $\tilde{l}, \tilde{r} \in K_M$, then for all $n \geq M$ the edge $[\tilde{p_1}, \tilde{p_2}]$ is not in $\DT_n(\tilde{E})$. Hence, the limit triangulation $\DT(\tilde{E})$ is well-defined and each of its edges are included in an empty disk, thus $\DT(\tilde{E})$ is a Delaunay triangulation.

If the points of $\tilde{E}$ are not in general position, we construct the
Delaunay triangulation as above by considering a sequence $(K_n)_{n\in \N}$ such
that each $K_{n+1}$ contains exactly one additional point of $\tilde{E}$
compared to $K_n$. Even though several Delaunay triangulations may exist for
$K_{n+1}$, we can identify a unique one by maximizing the number of triangles it
shares with the triangulation $K_n$. The limit triangulation $\DT(\tilde{E})$ is
thus well-defined and unique.

Note that we did not use the hyperbolic metric in our proof. The proofs are then
exactly the same in the Euclidean plane, and therefore the Delaunay
triangulation of an infinite set of points with no accumulation point also
exists in the Euclidean plane.

\end{document}